\documentclass[a4paper,reprint,twocolumn,notitlepage,aip,nofootinbib]{revtex4-2}
\usepackage[left=1.5cm,right=1.5cm,top=1cm,bottom=1.5cm,includeheadfoot]{geometry}
\usepackage[english]{babel}
\usepackage[T1]{fontenc}
\usepackage{tgtermes} 
\usepackage{tgheros} 

\usepackage{amssymb}
\usepackage{amsmath}
\usepackage{amsthm}
\usepackage{bm} 
\usepackage{bbm}

\usepackage{graphicx}
\usepackage[font=small]{caption}
\usepackage{subcaption}
\usepackage{ushort}
\usepackage{comment}
\PassOptionsToPackage{hyphens}{url} 
\usepackage[breaklinks=true]{hyperref}
\bibpunct{[}{]}{;}{n}{}{} 

\usepackage[shortlabels]{enumitem}
\usepackage[dvipsnames]{xcolor}
\usepackage{soul}
\usepackage{tikz}
\usetikzlibrary{arrows.meta,calc}

\definecolor{okBlue}{HTML}{0072B2}
\definecolor{okVermillion}{HTML}{D55E00}
\definecolor{okGreen}{HTML}{009E73}
\definecolor{okOrange}{HTML}{E69F00}
\definecolor{okSky}{HTML}{56B4E9}
\definecolor{okPurple}{HTML}{CC79A7}
\definecolor{inkDark}{HTML}{262626}
\definecolor{inkGrey}{HTML}{7F7F7F}

\colorlet{spinup}{okBlue}
\colorlet{spindown}{okVermillion}
\colorlet{lattice}{inkDark}
\colorlet{sitelabel}{inkGrey}
\colorlet{Uminf}{okBlue}        
\colorlet{Uneg}{okGreen}        
\colorlet{Uzero}{inkDark}       
\colorlet{Upos}{okVermillion}   

\tikzset{
  lattice bond/.style = {line width=0.8pt, color=lattice, line join=round},
  lattice site/.style = {circle, fill=lattice, inner sep=0pt, minimum size=3.2pt},
  curve/.style        = {line width=1.0pt},
  boundary/.style     = {line width=0.8pt, color=inkDark, dash pattern=on 3pt off 2pt},
  guide/.style        = {line width=0.6pt, dash pattern=on 3pt off 1.5pt on 0.8pt off 1.5pt},
  spin arrow/.style   = {line width=1.0pt,
                         -{Stealth[length=1.7mm,width=1.6mm,inset=0.3mm]}},
}

\newcommand{\spinhalf}{0.17}   
\newcommand{\spinsep}{0.075}   
\tikzset{
  spin none/.pic = {},
  spin u/.pic = {\draw[spin arrow, spinup]   (0,-\spinhalf) -- (0, \spinhalf);},
  spin d/.pic = {\draw[spin arrow, spindown] (0, \spinhalf) -- (0,-\spinhalf);},
  spin ud/.pic = {%
    \draw[spin arrow, spinup]   (-\spinsep,-\spinhalf) -- (-\spinsep, \spinhalf);
    \draw[spin arrow, spindown] ( \spinsep, \spinhalf) -- ( \spinsep,-\spinhalf);},
}

\newcommand{\triside}{1.45}
\tikzset{
  pics/hubtri/.style n args={4}{code={
    \pgfmathsetmacro{\ha}{0.5*\triside}
    \pgfmathsetmacro{\hh}{0.8660254*\triside}
    \coordinate (-s1) at (0,\hh);
    \coordinate (-s2) at (\ha,0);
    \coordinate (-s3) at (-\ha,0);
    \draw[lattice bond] (-s1) -- (-s2) -- (-s3) -- cycle;
    \foreach \s in {1,2,3} \node[lattice site] at (-s\s) {};
    \node[sitelabel, font=\scriptsize] at ($(-s1)+(0,-0.27)$)       {1};
    \node[sitelabel, font=\scriptsize] at ($(-s2)+(-0.30,0.15)$) {2};
    \node[sitelabel, font=\scriptsize] at ($(-s3)+( 0.30,0.15)$) {3};
    \node[font=\footnotesize] at (0,0.40*\hh) {$#1$};
    \pic at ($(-s1)+(0,0.30)$)  {spin #2};
    \pic at ($(-s2)+(0.21,0)$)  {spin #3};
    \pic at ($(-s3)+(-0.21,0)$) {spin #4};
  }},
} 

\newtheorem{theorem}{Theorem}

\newtheorem{lemma}{Lemma}
\newtheorem{dfn}{Definition}
\newtheorem{proposition}{Proposition}

\renewcommand{\i}{\mathrm{i}}

\DeclareMathOperator{\linspan}{span}
\DeclareMathOperator{\tr}{tr}
\DeclareMathOperator{\diag}{diag}

\newcommand{\be}{\begin{equation}}
\newcommand{\ee}{\end{equation}}
\newcommand{\ha}{\hat{a}}
\newcommand{\had}{\hat{a}^{\dagger}}

\newcommand{\Hxc}{\textrm{Hxc}}
\newcommand{\s}{\mathrm{s}}

\begin{document}

\title{The geometry of Kohn--Sham convergence:\\
An exact Hubbard triangle case study}

\author{Janne Nevalaita}
\affiliation{Department of Physics, Nanoscience Center, University of Jyv\"askyl\"a, Finland}

\author{Markus Penz}
\email{m.penz@inter.at}
\affiliation{Arnold Sommerfeld Center for Theoretical Physics,
\mbox{Ludwig-Maximilians-Universit\"at M\"unchen, Germany}}
\affiliation{Department of Computer Science, Oslo Metropolitan University,  Norway}

\author{Ilkka M\"akinen}
\affiliation{Department of Physics, Nanoscience Center, University of Jyv\"askyl\"a, Finland}

\author{Robert van Leeuwen}
\affiliation{Department of Physics, Nanoscience Center, University of Jyv\"askyl\"a, Finland}

\begin{abstract}
We investigate Kohn--Sham (KS) systems with a degenerate ground state in the framework of lattice density-functional theory. As an exactly solvable model, we use the Hubbard triangle at half filling, whose ground state is degenerate and for which we construct the eigenstates and the degeneracy region in density space analytically. By varying the external potential, we identify a region in potential space in which the interacting system is non-degenerate while its KS counterpart is degenerate. We show how the KS equations can be made to converge in this situation and construct the corresponding ensemble solutions. Our approach gives a fully geometrical interpretation of the convergence problem. As a by-product of the analysis, we obtain an exact expression for the Hartree-exchange-correlation functional in the strictly-correlated-electron limit.
\end{abstract}
\maketitle

\tableofcontents

\section{Introduction}
\label{sec:intro}

This work aims to elucidate some aspects of convergence of the Kohn--Sham (KS) equations of density-functional theory (DFT) for the case where
the KS system has a degenerate ground state. This is relevant to many situations in quantum chemistry, such as open-shell systems, bond breaking, and nearly degenerate systems like transition-metal compounds.
In KS theory a non-interacting system is introduced
with an external potential, known as the KS potential, that is constructed to generate the exact density of the interacting system.
Since the KS system is an artificial device, its ground-state degeneracy does not have to be equal to that of the interacting system.
These degeneracies are often related to level crossings as a function of some parameter in the Hamiltonian, such as the nuclear positions
in a molecule, or the strength of the interaction in model Hamiltonians. Such level crossings generally occur for different values
of the parameters in the KS system and the real system. For example, at a given bond distance in a molecule the KS system may be degenerate
while the true system is not~\cite{Schipper1998,schipper1999,Chai2012-TAO-DFT,Nygaard2013,Nygaard2013_2}.
In Ref.~\cite{schipper1999} it is demonstrated for the $\mathrm{H}_2 + \mathrm{H}_2$ reaction that the KS system is degenerate over a continuous interval of rectangular geometries near the square, whereas the corresponding interacting ground state stays non-degenerate. 
Interestingly, this was found not only for the exact KS functional but also for approximate functionals such as the local density and generalized gradient approximations.
A similar phenomenon was observed when changing the nuclear charge in the beryllium atom \cite{Morrison2002,ullrich2002}, where above a critical value the KS system becomes degenerate while the interacting system is only nearly degenerate.
\citet{Nygaard2013_2} found a similar situation for the ozone molecule with the Becke--Lee--Yang--Parr exchange-correlation functional~\cite{Becke88,LYP}, where over a range of bond angles the KS system is degenerate, which they attributed to the near-degeneracy of two configurations.
From these examples we infer that such a situation can generally be expected when the interacting system is nearly degenerate and a parameter controlling the external potential, such as a bond distance, nuclear charge or bond angle, can be tuned to drive the KS system into a degenerate state.
Several works~\cite{Schipper1998,schipper1999,Kraisler2009,Nygaard2013,Nygaard2013_2} have addressed this situation, as it leads to both conceptual and numerical issues in KS convergence. Instead of the standard orbital fillings,
one needs to consider fractional occupations for the degenerate orbitals to converge to the right density~\cite{Gould:2026}.
Understanding this problem is thus of great practical interest. However, a systematic theory
to address this issue is lacking and the goal of this work is therefore to gain deeper insight into KS convergence in near-degeneracy situations. We do so by giving a fully geometrical analysis of the problem using the concept of degeneracy regions that we explored in earlier work \cite{GraphDFT,Penz2023geometryof,Penz2024-Perspective}.

Apart from the KS convergence issue \cite{Nygaard2013,Nygaard2013_2}, there is also the fundamental issue of (pure-state) $v$-representability.
On lattices, every density in the interior of the density domain is provably ensemble $v$-representable~\cite{CCR1985,GraphDFT} at least.
Cases that show the failure of pure-state $v$-representability have been explicitly constructed on lattices and appear exactly with (at least 3-fold) degeneracy~\cite{GraphDFT,Penz2023geometryof}. Moreover, inside the degeneracy regions, densities that are pure-state $v$-representable with complex coefficients in the lattice basis are not
pure-state $v$-representable with only real coefficients~\cite{Penz2023geometryof,Penz2025}. This becomes relevant for electronic-structure calculations, as many quantum chemistry codes are based on real orbitals.

In the present work, we consider the Hubbard triangle at half filling as an exactly solvable interacting system with a degenerate ground state. This corresponds to an interacting three-particle problem, for which we then also consider the auxiliary non-interacting KS system. Since we can completely characterize which
densities in the system correspond to a degenerate ground state, we are able to choose
the interacting system in such a way that the corresponding KS system is indeed degenerate. The density then belongs to a so-called degeneracy region, which
can be defined geometrically~\cite{Penz2023geometryof}. 
We explicitly show that, in analogy to the examples mentioned,
there is a continuous range of external potentials applied to the interacting system for which the KS system
is degenerate while the interacting system is not.
The Hubbard triangle is thus
one of the simplest systems that  shows all the essential features necessary to analyze 
the KS convergence problem in near-degeneracy situations.
In the absence of an external potential we are able to solve for the eigenstates of the interacting model completely analytically and
determine its degeneracy region as a function of the two-body interaction strength, while under applied potentials we analyze the situation using perturbation theory. 
An analytical solution was obtained earlier by Schumann~\cite{Schumann:2008} by use of conservation laws with the help of computer algebra~\cite{Schumann:2002}. Here we give a considerably more compact result, together with a step-by-step derivation that expresses the eigenvectors in terms of just three real coefficients.
The Hubbard triangle has also been studied numerically~\cite{Matveev2006}, including in a DFT context with applied potentials~\cite{Ullrich2019}.
Since the simpler two-site Hubbard model has been used extensively
as a benchmark in the many-body~\cite{Olsen2014,Giesbertz2018,Lani2024,Pavlyukh:2024} and DFT literature~\cite{schonhammer1987discontinuity,Fuks2014,Carrascal2015,Giarrusso2023} 
we expect our compact analytic results to be useful for benchmarking approximate methods in the case of a degenerate ground state.
More generally, the model deepens our understanding of degeneracies in lattice DFT~\cite{englisch1983vrep-PF,CCR1985,Schoenhammer1995,Lima:2002,ullrich2005nonuniqueness-spin,ijas2010lattice,Xianlong2012,saubanere2014lattice,dimitrov2016exact,RoesslerVerdozzi2018,Coe2019,GraphDFT,Penz2024-Perspective}.
Importantly, these insights carry over to the continuum setting of quantum chemistry, where analogous degeneracy regions emerge~\cite{Penz2023geometryof}.

The paper is structured as follows. In Section~\ref{sec:Hubbard-analyt} we give an analytic derivation for the solution of the Hubbard triangle. 
Section~\ref{sec:deg-reg} then treats the appearance of degeneracy regions linked to the ground-state solution in density space. The model is then discussed in the context of lattice DFT in Section~\ref{sec:DFT}.
The issues regarding KS convergence for cases where the KS system is degenerate while the interacting system is not
are discussed in Section~\ref{sec:KS} together with a method for convergence built on ensembles. We conclude in Section~\ref{sec:conclusions} and include appendices to cover the more technical results.

\section{Analytic solution of the Hubbard triangle at half filling}
\label{sec:Hubbard-analyt}

\subsection{Hamiltonian of the Hubbard triangle}

The first part of our paper is devoted to the derivation of an analytic solution
of the smallest possible Hubbard lattice with a non-trivial degeneracy in the ground state at half filling.
For this we choose a triangle lattice, because its point group is the smallest non-abelian 
group and allows for a two-dimensional irreducible representation.
The second-quantized form of the Hamiltonian of the triangular three-site Hubbard model is given by
\be\label{eq:Hubbard-H}
H = T+ W=\sum_{\sigma}\sum_{i,j=1}^3h_{ij}\hat{a}^\dagger_{i\sigma}\hat{a}_{j\sigma}+U\sum_{i=1}^3\hat{\rho}_{i\uparrow}\hat{\rho}_{i\downarrow},   
\ee
where the first term $T$ is the one-body kinetic-energy operator and the second term $W$ is the two-body interaction operator, depending on an interaction strength $U$. 
The matrix elements $h_{ij}$ of the single particle Hamiltonian are given by 
\be\label{eq:small-h}
    h = t
\begin{pmatrix}
 0 & -1 & -1 \\
 -1 & 0 & -1 \\
 -1 & -1 & 0 \\
\end{pmatrix}
\ee
and the $\hat{a}^\dagger_{i\sigma}$ and $\hat{a}_{i\sigma}$ are the creation and annihilation operators for spin $\sigma$ on site $i$. The density operators are defined as $\hat{\rho}_{i\sigma}=\had_{i\sigma}\ha_{i\sigma}$
and $t$ is the hopping parameter. We set $t=1$ without loss of generality by measuring all energies in units of $t$.

The single-particle Hilbert space is six-dimensional, where each vector has three components for spin up (which may be taken to be the first three
components) and three components for spin down. Thus, if we denote by $e_i$ the standard basis in $\mathbb{R}^3$,
we can define $e_{i \sigma}$ with $\sigma \in \{ \uparrow, \downarrow \}$ as
\begin{equation}
    e_{i \uparrow} = (e_i, 0), \quad \quad e_{i\downarrow} = (0,e_i),
\end{equation}
where $0$ denotes the zero vector in  $\mathbb{R}^3$.

For our study we take the Hubbard triangle to be at half filling with three electrons. This means
that the anti-symmetric Hilbert space has ${ 6 \choose 3}=20$ dimensions. 
A general Slater determinant in
our system is then of the form
\begin{equation}
    \Psi_{ijk} = \phi_i \wedge \phi_j \wedge \phi_k ,
\end{equation}
where $\{\phi_i \}$ is a set of orthonormal orbitals and we used the usual wedge product for $n$ orbitals,
\begin{equation}
    \phi_1 \wedge \ldots \wedge \phi_n = \frac{1}{\sqrt{n!}} \sum_\pi (-1)^\pi \phi_{\pi (1)} \otimes \ldots \otimes \phi_{\pi (n)},
\end{equation}
summing over all permutations $\pi$ of $n$ elements. We will use the set
of Slater determinants with lattice-site spin orbitals $\{ e_{i \sigma} \}$ as our many-body basis in anti-symmetric Hilbert space.

We note that the Hamiltonian does not mix spin states, so its matrix representation is block diagonal with respect to sectors of constant total spin $S_z$. For three particles, the possible values of $S_z$ are $S_z = \pm1/2,\pm3/2$. The cases $S_z=\pm3/2$ are trivial, because the only allowed states are $e_{1\uparrow}\wedge e_{2\uparrow}\wedge e_{3\uparrow}$ for $S_z=3/2$ and $e_{1\downarrow}\wedge e_{2\downarrow}\wedge e_{3\downarrow}$ for $S_z=-3/2$. There is no $U$-dependence since no site is doubly occupied, and acting with $T$ (and hence $H$) gives zero. The cases $S_z=\pm 1/2$ are more interesting. There are $\binom{3}{2}\cdot\binom{3}{1}=9$ basis vectors with spin combinations either $\uparrow\uparrow\downarrow$ or $\downarrow\downarrow\uparrow$. The matrix representation therefore has two identical $9\times9$ blocks. Hence, to solve the model it is enough to consider the $S_z=1/2$ case, because the $S_z=-1/2$ solution will be the same with all spins flipped. We introduce the following shorthand notation for Slater determinants (configuration states),
\be
   e_I =  e_{ijk} = e_{i\uparrow}\wedge e_{j\uparrow}\wedge e_{k\downarrow},
\ee
with multi-index $I=(ijk)$, and $i<j$ for the basis vectors that we will use in the 9-dimensional subspace.
The basis vectors $\{e_I\}_I$ can be separated into two types, based on whether they contain a doubly occupied site or not. We therefore split the $S_z=1/2$ Hilbert space into two parts: the subspace with double-occupations is spanned by the vectors
\be
\label{eq:Dspace}
    \mathcal{D} = \linspan\{e_{121},e_{122},e_{131},e_{133},e_{232},e_{233}\},
\ee
and the subspace with only single occupations by the vectors
\be
\label{eq:Sspace}
    \mathcal{S} = \linspan\{e_{123},e_{132},e_{231}\}.
\ee
The matrix representation of $W$ is diagonal with $W_{II}=U$ if $e_I\in \mathcal{D}$ and zero otherwise. Using the ordering of the basis vectors from Eq.~\eqref{eq:Dspace} and then Eq.~\eqref{eq:Sspace}, the Hamiltonian matrix has the form
\be
   H = \left(
\begin{array}{c|c}
H_\mathcal{D} & C \\
\hline
C^\top & 0
\end{array}\right),
\ee
where
\be
    H_\mathcal{D} =\! 
\begin{pmatrix}
 U & -1 & -1 & 0 & 0 & 0 \\
 -1 & U & 0 & 0 & 1 & 0 \\
 -1 & 0 & U & -1 & 0 & 0 \\
 0 & 0 & -1 & U & 0 & -1 \\
 0 & 1 & 0 & 0 & U & -1 \\
 0 & 0 & 0 & -1 & -1 & U \\
\end{pmatrix}\!,\;
    C =\!
\begin{pmatrix}
 -1 & 0 & 1 \\
 -1 & -1 & 0 \\
 0 & -1 & -1 \\
 -1 & -1 & 0 \\
 0 & -1 & -1 \\
 1 & 0 & -1 \\
\end{pmatrix}\!.
\ee
The problem is thus reduced from the full 20-dimensional Hilbert space to the eigenvalue problem for the $9\times 9$ matrix $H$, which we will further reduce to a single $3\times 3$ problem below. We start with the eigenvalues.

\subsection{Energy eigenvalues}

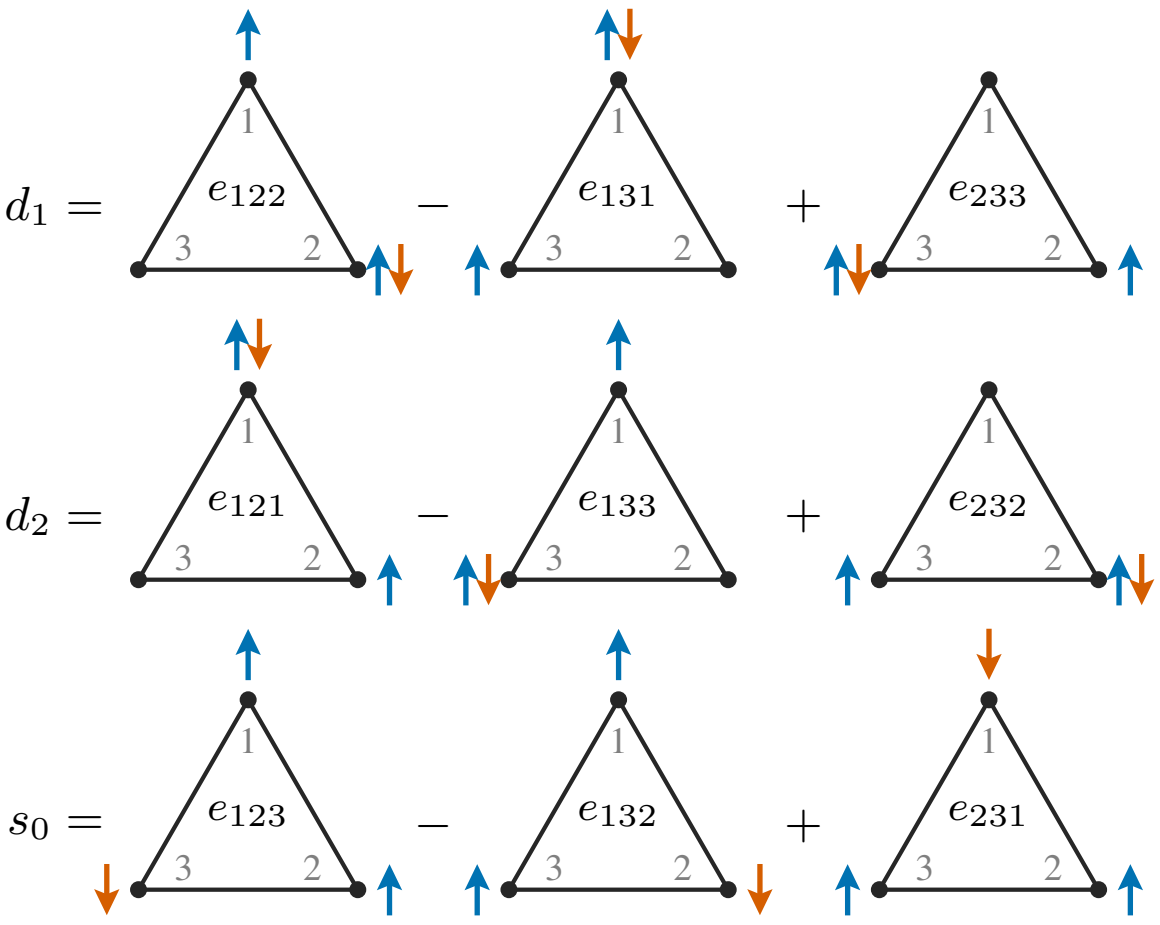
\begin{figure}
    \centering
    \begin{tikzpicture}
      \def\dx{2.45}     
      \def\dy{2.05}     
      \def\xa{1.55}     
      \pgfmathsetmacro{\ym}{0.29*\triside} 
      \newcommand{\hubrow}[5]{%
        \node[anchor=east] at (0.80,#1+\ym) {$#2 ={}$};
        \pic at (\xa,#1)           {hubtri=#3};
        \node at (\xa+0.5*\dx,#1+\ym) {$-$};
        \pic at (\xa+\dx,#1)       {hubtri=#4};
        \node at (\xa+1.5*\dx,#1+\ym) {$+$};
        \pic at (\xa+2*\dx,#1)     {hubtri=#5};
      }
     
      \hubrow{0}{d_1}
        {{e_{122}}{u}{ud}{none}}
        {{e_{131}}{ud}{none}{u}}
        {{e_{233}}{none}{u}{ud}}
     
      \hubrow{-\dy}{d_2}
        {{e_{121}}{ud}{u}{none}}
        {{e_{133}}{u}{none}{ud}}
        {{e_{232}}{none}{ud}{u}}
     
      \hubrow{-2*\dy}{s_0}
        {{e_{123}}{u}{u}{d}}
        {{e_{132}}{u}{d}{u}}
        {{e_{231}}{d}{u}{u}}
    \end{tikzpicture}
    \caption{Schematic representation of the eigenvectors $d_1$, $d_2$, and $s_0$, given in Eq.~\eqref{eq:phi_functions}. Sites are labeled at the corners and the corresponding basis vector is given in the center of the triangle. Up arrows indicate occupation by a spin up particle and down arrows by a spin down particle.}
    \label{fig:phi_states}
\end{figure}

The eigenvalues of the Hamiltonian matrix are the zeros of its characteristic polynomial, given by
\be
    P_H(\epsilon) = \epsilon  (U-\epsilon )^2 \left(\epsilon ^3+\epsilon  \left(U^2-9\right)-2 \epsilon ^2 U+6
   U\right)^2.
\ee
Three eigenvectors can be found immediately
\begin{align}
 \label{eq:phi_functions}
 \begin{split}
 d_1 &=  \frac{1}{\sqrt{3}} ( e_{122} - e_{131} + e_{233} ), \\
 d_2 &=  \frac{1}{\sqrt{3}} ( e_{121} - e_{133} + e_{232} ), \\
 s_0 &=  \frac{1}{\sqrt{3}} ( e_{123} - e_{132} + e_{231} ),
 \end{split}
\end{align}
where $d_1,d_2\in \mathcal{D}$ have eigenvalue $\epsilon = U$, and $s_0 \in \mathcal{S}$ has eigenvalue $\epsilon =  0$. These vectors are invariant under cyclic permutation of their indices, i.e., rotations, as can be seen from the schematic in Fig.~\ref{fig:phi_states}. 

\begin{figure}
    \centering
    \includegraphics[width=\linewidth]{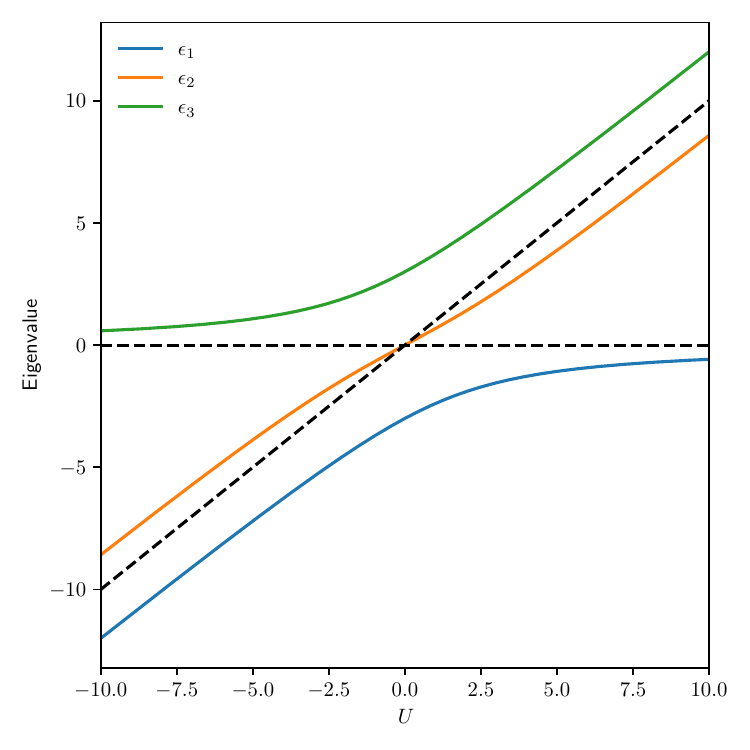}
    \caption{Eigenvalues of $H$ as a function of on-site interaction strength $U$. Solid lines correspond to the eigenvalues given by the roots of the third order polynomial $P$ and dashed lines correspond to eigenvalues $\epsilon = 0$ and $\epsilon=U$. At $U\neq 0$, eigenvalue $\epsilon = 0$ has a multiplicity of one and all others have a multiplicity of two.}
    \label{fig:eigs}
\end{figure}

The other eigenvalues are the roots of the third-order polynomial
\be
\label{eq:charpol3}
    P(\epsilon) = \epsilon ^3-2 U \epsilon ^2 + \left(U^2-9\right)\epsilon+6U.
\ee
These roots appear with a multiplicity of two in $P_H (\epsilon)$ and thus correspond to two-fold degenerate eigenspaces. Because the real Hamiltonian is symmetric, the eigenenergies are real and therefore $P$ has three real roots for all $U$. To calculate them, we perform a change of variable $\epsilon = x+2U/3$ that shifts the inflection point to the origin, removing the second order term. In the new variable, the polynomial attains the form
\be
    p(x) = x^3-\frac{27+U^2}{3}x+\frac{2U^3}{27}
\ee
and has three roots that have well-known expressions in terms of trigonometric functions. If we define the variable
\be
\label{varphi_U}
    \varphi(U) = \frac{1}{3}\arccos\left[\left( \frac{-U}{\sqrt{27+U^2}} \right)^3\right],
\ee
then the roots of $p(x)$ are given by
\be
    x_k = \frac{2}{3}\sqrt{27+U^2}\cos\left(\varphi(U)+\frac{2\pi k}{3} \right),
\ee
with $k = 1,2,3$, and changing back to $\epsilon$ gives us the eigenenergies
\be
\label{eq:calHepsilon}
   \epsilon_k =  \frac{2}{3}\left(U+\sqrt{27+U^2}\cos\left(\varphi(U)+\frac{2\pi k}{3} \right) \right),
\ee
with the strict ordering $\epsilon_1<\epsilon_2<\epsilon_3$. The eigenenergies satisfy the $U$-reflection relations $\epsilon_k (-U)=-\epsilon_{4-k} (U)$ for $k=1,2,3$ as a consequence of particle-hole symmetry. This can be seen in Fig.~\ref{fig:eigs}, where we display them as a function of $U$. We see that
the lowest curve $\epsilon_1 (U)$ (in blue), which represents the doubly degenerate ground state in the $S_z=1/2$ sector, never crosses any other curves
as a function of $U$, which simplifies our subsequent analysis. 

\subsection{Rotational symmetry}

We solve for the eigenstates of the Hubbard triangle by taking advantage of the system's rotational symmetry. 
A rotation $R$ of the system by an angle $2 \pi /3$ is defined by a cyclic permutation of the indices in $I$
of the basis functions $e_I$, i.e., $(\pi(1),\pi(2),\pi (3) )=(2,3,1)$. 
The action of $R$ on the basis states follows from relabeling the sites in the wedge product,
$R\, e_{ijk} = e_{\pi(i)\uparrow}\wedge e_{\pi(j)\uparrow}\wedge e_{\pi(k)\downarrow}$, and restoring the
ordering convention for the two spin-up indices, which yields a minus sign if they are exchanged,
\be
R\, e_{ijk} =
\begin{cases}
\phantom{-}e_{\pi(i)\pi(j)\pi(k)} & \text{if } \pi(i) < \pi(j),\\
-e_{\pi(j)\pi(i)\pi(k)} & \text{if } \pi(i) > \pi(j).
\end{cases}
\ee
For example, $R e_{123} = e_{231}$ and $R e_{233} = -e_{131}$.
The rotation $R$ maps the spaces $\mathcal{S}$ and $\mathcal{D}$ to themselves, since it only permutes sites and does not change occupation numbers, i.e., rotations do not create or remove double occupations.
Furthermore, it is readily checked by acting with $R$ on the vectors $d_1,d_2,s_0$ in Eq.~\eqref{eq:phi_functions} that they are indeed invariant under rotations. In fact, they span the subspace of all rotationally invariant vectors.

Since the Hamiltonian $H$ is rotationally invariant, it commutes with $R$,
\be
[H, R] = 0.
\ee
At first sight, it would make sense to express $H$ in an eigenbasis of $R$. The rotation $R$ has eigenvalues $e^{2\pi k i /3}$, for $k \in \{-1,0,1\}$ (because $R^3=1$) and, since $R$ is represented by a real matrix, an eigenvector of $R$ for $k \neq 0$ would therefore be complex. However, in our subsequent application to lattice DFT we want to find \emph{real} eigenvectors, as they characterize the boundaries of the degeneracy regions in density space, a concept which will be discussed in Section~\ref{sec:deg-reg}. Furthermore, having real wave-function coefficients instead of complex ones considerably simplifies obtaining analytic solutions for the eigenvector coefficients
themselves.

We therefore proceed along a different route that stays in the real domain. Consider the matrix
\be
\mathcal{J} = \frac{1}{\sqrt{3}} ( R - R^\top), \quad \mathcal{J}^\top = - \mathcal{J}, \quad [H, \mathcal{J} ] =0,
\ee
where $R^\top=R^{-1}$ is the transposed rotation matrix. As we shall see, the matrix $\mathcal{J}$ introduces a complex structure, which allows us to take full advantage of the rotation symmetry and the fact that $H$ commutes with $\mathcal{J}$. Let us first deduce one more property of $\mathcal{J}$. It holds
\be
\mathcal{J}^2 = \frac{1}{3} (R + R^\top -2) = P_0 - 1,
\ee
where
$
P_0 =\frac{1}{3} (1 + R + R^\top)
$
and we have used the relation $R^3=1$. The $P_0$ matrix is the orthogonal projector on the $R$-invariant subspace, i.e., $R P_0=P_0$. 
The vectors in Eq.~\eqref{eq:phi_functions} satisfy  $d_1,d_2,s_0 \in \ker{\mathcal{J}}$, because $P_0$ maps these rotationally invariant vectors to themselves.
The remaining six eigenvectors, with eigenvalues corresponding to the roots of the third order polynomial in Eq.~\eqref{eq:charpol3}, are elements of the orthogonal complement $V = (\ker \mathcal{J})^\perp$. In this space, we have
\be
\left. \mathcal{J}^2 \right|_{V} =-1,
\ee
since $P_0$ projects every element of $V$ to zero. 
If $v$ is a vector in $V$ then the vector $\mathcal{J}v$ is orthogonal to it, i.e., $v\perp\mathcal{J}v$ for all $v\in V$.
In the space $V$ the $\mathcal{J}$ operation thus acts like an imaginary unit, which rotates a vector by an angle $\pi/2$.
This elegant mathematical structure is known as a {\em complex structure on $V$}~\cite{PiccioneTausk:book}.
It immediately gives some very useful insights into the problem and it is defined as follows.

\begin{dfn}
Let $V$ be an even-dimensional real vector space with inner product, then a {\em complex structure $\mathcal{J}$} is a linear map on $V$ such that $\mathcal{J}^2=-1$. Furthermore,  a {\em Lagrangian subspace} is defined to be
a subspace $X\subset V$ such that $X \perp \mathcal{J}X$ and $V=X \oplus \mathcal{J}X$.
\end{dfn}

In the remainder of this section we make essential use of the following lemma.

\begin{lemma}
\label{lem:complex-struct}
Let $H: V \rightarrow V$ be a real symmetric linear mapping on a real inner product space $V$ of even dimension with a complex structure $\mathcal{J}$.
The complex structure is required to be compatible with the inner product, $\langle v|w \rangle = \langle \mathcal{J}v|\mathcal{J}w \rangle$, and fulfills $[H, \mathcal{J}]=0$.
Then it holds:
\begin{enumerate}[(a)]
\item\label{lem:complex-struct:item:eigenspace} Every eigenspace of $H$ is $\mathcal{J}$-invariant and of even dimension. All eigenvectors come in pairs $(v, \mathcal{J}v)$ with $v \perp \mathcal{J}v$ that share the same eigenvalue.
\item\label{lem:complex-struct:item:Lagrangian-subspace} For any Lagrangian subspace $X$ with basis $(x_1, \ldots,x_n)$ the matrix $H$ in the basis $(x_1, \ldots,x_n, y_1, \ldots, y_n)$ with $y_i = \mathcal{J} x_i$ is
\be
H = \begin{pmatrix} 
A & - B \\ B & A
\end{pmatrix}, \quad A^\top = A , \quad B^\top = -B.
\ee
\item\label{lem:complex-struct:item:family} The family $X(\theta) = e^{\theta \mathcal{J}} X = (\cos \theta + \sin \theta \, \mathcal{J}) X$ of Lagrangian subspaces produces identical matrix representations of $H$. The matrices $A$
and $B$ are $\theta$-independent because $e^{\theta \mathcal{J}}$ is a real orthogonal transformation that commutes with $H$.
\end{enumerate}
\end{lemma}

The proof of the lemma, given in Appendix~\ref{app:proof}, uses the powerful properties of $\mathcal{J}$, including its anti-symmetry $\mathcal{J}^\top=-\mathcal{J}$, anti-involutarity $\mathcal{J}^2=-1$, and the fact that $\mathcal{J}$ commutes with the Hamiltonian $H$. Applied to the Hubbard triangle, we can see that the three roots of the third order polynomial Eq.~\eqref{eq:charpol3} correspond to three two-dimensional eigenspaces of the six-dimensional space $V$, each spanned by eigenvector pairs $(v_1, \mathcal{J}v_1)$,
$(v_2, \mathcal{J}v_2)$, and $(v_3, \mathcal{J}v_3)$. In the basis $(v_1,v_2,v_3, \mathcal{J}v_1,\mathcal{J}v_2,\mathcal{J}v_3)$ the Hamiltonian matrix thus blocks as in Lemma~\ref{lem:complex-struct}\ref{lem:complex-struct:item:Lagrangian-subspace}, where $A$ and $B$ are now $3 \times 3$ matrices. 
We choose the first six basis vectors as above according to a Lagrangian subspace in $V$ and the last three to be $\{d_1, d_2, s_0 \}$ 
spanning $\ker \mathcal{J}$. Then in this basis the Hamiltonian attains the form
\be
H =\begin{pmatrix} 
A & - B \\ B & A
\end{pmatrix}
\oplus
 \begin{pmatrix} 
U & 0 & 0 \\ 0 & U & 0 \\ 0 & 0 & 0
\end{pmatrix}.
\label{blocking1}
\ee
In the following section we will show that a Lagrangian subspace can be chosen such that $B=0$ and hence the structure simplifies to
\be
H= A \oplus A \oplus
\begin{pmatrix} 
U & 0 & 0 \\ 0 & U & 0 \\ 0 & 0 & 0
\end{pmatrix},
\ee
thereby reducing the whole problem to a \emph{single} $3 \times 3$-problem with a real symmetric matrix $A$, sparing us the trouble of diagonalizing a $9\times 9$ matrix.
 
 \subsection{Blocking procedure}

 If we denote by $\mathcal{S}'$ the subspace of $\mathcal{S}$ orthogonal to $s_0$ and by $\mathcal{D}'$ the subspace
 of $\mathcal{D}$ orthogonal to $d_1, d_2$, we can write
 \begin{alignat}{2}
 \mathcal{S} &= \ker \mathcal{J} |_\mathcal{S} \oplus \mathcal{S}', \quad \quad & \mathcal{S}' &= \mathcal{J} \mathcal{S}, \\
 \mathcal{D} &= \ker \mathcal{J} |_\mathcal{D} \oplus \mathcal{D}', \quad \quad & \mathcal{D}' &= \mathcal{J} \mathcal{D},
 \end{alignat}
 where $\dim \mathcal{S}'=2$ and $\dim \mathcal{D}'=4$. So the vector space $V$ we discussed in the previous section has the decomposition
 \be
 V = (\ker \mathcal{J})^\perp = \mathcal{S}' \oplus \mathcal{D}'.
 \ee
 It contains a two-dimensional subspace $\mathcal{S}'$ spanned by basis vectors with only singly occupied lattice sites, and a four-dimensional subspace $\mathcal{D}'$ spanned by vectors with double occupations.
We want to construct a useful basis for $V$ such that we can apply Lemma~\ref{lem:complex-struct} optimally by constructing a {\em$U$-independent} basis that produces as many zeros in the Hamiltonian matrix as possible. To do this, we will first perform a subspace diagonalization in the doublon space $\mathcal{D}$.
The characteristic polynomial of the block $H_\mathcal{D}$ is given by
\be
P_\mathcal{D}(\lambda) = ( \lambda - U)^2 ( (\lambda - U)^2-3)^2,
\ee
so that the eigenvalues are $\lambda\in\{\kappa_-, \kappa_+, U\}$ with $\kappa_{\pm} = U \pm \sqrt{3}$.
The eigenstates that correspond to the eigenvalue $\lambda=U$ are precisely the exact eigenstates
$d_1$ and $d_2$ of $H$ that we obtained before in Eq.~\eqref{eq:phi_functions}.

Now choose a normalized vector $s$ so that $s \perp s_0$.  Then the triple of vectors $(s, \mathcal{J} s, s_0)$ forms an orthonormal basis of $\mathcal{S}$.
The orthonormality of this triple is readily checked: $\langle s | \mathcal{J}s \rangle=0$ since $\mathcal{J}$ is anti-symmetric, and $\langle s_0| \mathcal{J}s \rangle=0$ since $s_0 \in \ker \mathcal{J}$.
So we can find an orthogonal transformation 
$\mathcal{O} = \mathcal{O}_1 \oplus \mathcal{O}_2$,
where $\mathcal{O}_1$ is any orthogonal transformation that diagonalizes the real $H_\mathcal{D}$ and
$\mathcal{O}_2$ transforms to the orthonormal basis $(s, \mathcal{J} s, s_0)$ in $\mathcal{S}$. 
Then in any eigenbasis of $H_\mathcal{D}$, combined with the basis $(s, \mathcal{J} s, s_0)$ of $\mathcal{S}$, the Hamiltonian matrix attains the form
\be
H =
\left(
\begin{array}{cccccc|ccc}
\kappa_- & 0 & 0  & 0 & 0 & 0 &* & * & 0 \\
0 & \kappa_- & 0  & 0 & 0 & 0 &* & * & 0 \\
0 & 0 & \kappa_+ & 0 & 0 & 0 &* & *& 0 \\
0 & 0 & 0  & \kappa_+ & 0 & 0 &* & * & 0 \\
0 & 0 & 0  & 0 & U & 0 &0 & 0 & 0 \\
0 & 0 & 0 & 0 & 0 & U &0 & 0 & 0 \\
\hline
* & * & *  & * & 0 & 0 &0 & 0 & 0 \\
* & * & * & * & 0 & 0 &0 & 0 & 0 \\
0 & 0 & 0 & 0 & 0 & 0 &0 & 0 & 0 
\end{array}
\right),
\ee
where $*$ denotes a non-zero matrix element, the value of which depends on $s$ and on the basis choices in the degenerate eigenspaces. The precise basis choice is irrelevant, as our construction procedure below never needs them. The last row and column of the matrix are identically zero because we chose $s_0$ as the last basis vector for $\mathcal{S}$,
which is an eigenstate of $H$ with eigenvalue zero.

Now we reorder the basis so that the basis vectors in $V$ come first, followed by those in $\ker \mathcal{J}$, so that the reordered Hamiltonian has the form
\be
H =
\left(
\begin{array}{ccc|ccc|ccc}
\kappa_- & 0 & *  & 0 & 0 & *&0 & 0 & 0 \\
0 & \kappa_+ & *  & 0 & 0 & * &0 & 0 & 0 \\
*& * &  0 & * & * & 0 & 0 & 0  & 0\\
\hline
0 & 0 & *  & \kappa_- & 0 & * &0 & 0 & 0 \\
0 & 0 & *  & 0 & \kappa_+ & * &0 & 0 & 0 \\
* & * & 0 & * & * & 0 &0 & 0 & 0 \\
\hline
0 & 0 & 0  & 0 & 0 & 0 & U & 0 & 0 \\
0 & 0 & 0 & 0 & 0 & 0 &0 & U & 0 \\
0 & 0 & 0 & 0 & 0 & 0 &0 & 0 & 0 
\end{array}
\right).
\ee
This recovers the form anticipated in Eq.~\eqref{blocking1}. The row and column numbers $\{1,2,4,5 \}$ describe matrix elements of $H$ 
in the doublon space $\mathcal{D}'$, whereas the row and columns with numbers $\{3,6 \}$ contain matrix elements between the singly occupied
states $s$ and $\mathcal{J} s$ in $\mathcal{S}'$ which hence are zero.

We now show how to make the off-diagonal $B$-blocks in this equation completely zero by a suitable transformation, which crucially
simplifies the problem to that of a single diagonalization of a real symmetric $3 \times 3$-matrix.

Let $W_-$ be the two-dimensional eigenspace corresponding to eigenvalue $\kappa_-$ and let  $W_+$ be the two-dimensional eigenspace corresponding to eigenvalue $\kappa_+$.
The two orthonormal eigenvectors in each of these spaces are not unique, but the orthogonal projectors $P_-$ and $P_+$ on these spaces are basis independent. The general formula of an eigenspace projector of a matrix $A$ with eigenvalues $\lambda_j$ is given by
\be
P_{\lambda_i} = \prod_{\lambda_i \neq \lambda_j} \frac{A - \lambda_j }{\lambda_i -\lambda_j}.
\ee
Applying this formula to our case, with $A=H_\mathcal{D}$ and $\lambda_i \in \{ \kappa_\pm, U \}$, we find that
\be
P_\pm = \frac{1}{6} \left( T_\mathcal{D}^2 \pm \sqrt{3}T_\mathcal{D} \right)
\label{projectors},
\ee
where $T_\mathcal{D} = H_\mathcal{D} - U I $ is the kinetic energy operator restricted to the space $\mathcal{D}$ and which thus acts as the zero operator on the space $\mathcal{S}$.
We will use these eigenspace projectors in the basis construction procedure of the proposition below.

The geometric idea is simply
to let $Ts$ lie in a plane $W_s$ spanned by an eigenvector in $W_-$ and another eigenvector in $W_+$.
These spanning vectors are constructed using $P_\pm$. We then choose complementary
basis vectors in the space $\mathcal{J} W_s$ orthogonal to it, so that in this way $Ts$ has no component with respect to the
eigenvectors in $\mathcal{J} W_s$ and thus the $B$-block vanishes.
We make this statement precise as follows.

\begin{proposition}\label{prop:blocks}
Choose $s \perp s_0$ and define 
\begin{alignat}{2}
y_- &= P_- T s, \quad \quad & y_+ &= P_+ \,T s, \\ d_-& = \frac{y_-}{\| y_- \|}, \quad \quad & d_+ &= \frac{y_+}{\| y_+ \|}.
\end{alignat}
Then in the basis $(d_-,d_+,s, \mathcal{J} d_-,  \mathcal{J} d_+, \mathcal{J} s , d_1, d_2, s_0)$ the Hamiltonian matrix blocks as
\be
H = \mathcal{H} \oplus \mathcal{H} \oplus
 \begin{pmatrix} 
U & 0 & 0 \\ 0 & U & 0 \\ 0 & 0 & 0
\end{pmatrix},
\label{H_blocking}
\ee
where $\mathcal{H}$ is of the form
\be
\label{Hmat_structure}
\mathcal{H} =
\begin{pmatrix}
\kappa_- & 0 & c_- \\
0 & \kappa_+  & c_+ \\
c_- & c_+ & 0
\end{pmatrix}
\ee
and $c_- = \langle d_-|T s \rangle = \| y_- \|$ and $c_+ = \langle d_+|T s \rangle = \| y_+ \|$.
\end{proposition}
The proof can be found in Appendix~\ref{app:Heigs:proof}.
To construct the basis
we start by selecting a vector $s \perp s_0$. Since $s_0$ is given explicitly by Eq.~\eqref{eq:phi_functions}, we can
readily choose such a vector and we take
\be
\label{eq:s}
s = \frac{1}{\sqrt{6}} ( 2 e_{123} + e_{132} - e_{231} ).
\ee
The vectors $d_\pm$ are now found by applying the projectors $P_\pm$ of Eq.~\eqref{projectors} to $Ts$ and normalizing.
The details of the construction of the explicit basis can be found in Appendix~\ref{app:Heigs:explicit}
and it leads to vectors $d_\pm$ for which
\be
c_\pm = \langle d_\pm | T s \rangle = \sqrt{3} .
\ee
We thus obtain
\be
\mathcal{H} 
=
\begin{pmatrix}
U - \sqrt{3} & 0 & \sqrt{3} \\
0 & U + \sqrt{3}   & \sqrt{3} \\
 \sqrt{3} &  \sqrt{3} & 0
\end{pmatrix}.
\label{H_U_matrix}
\ee
The basis $(d_-,d_+,s, \mathcal{J} d_-, \mathcal{J} d_+, \mathcal{J} s, d_1,d_2, s_0)$ thus blocks the Hamiltonian
as in Eq.~\eqref{H_blocking} with $\mathcal{H}$
explicitly given by Eq.~\eqref{H_U_matrix}.
We thus obtained a {\em $U$-independent} basis that reduces the whole problem to that of
a single real symmetric $3 \times 3$-matrix problem.
The whole $U$ dependence of all eigenvectors is concentrated in $3$ real expansion coefficients with respect to
our constructed basis. To find these coefficients,
we use an elegant formula, popularized in a
recent article by \citet{Denton_2021} but which already goes back to \citet{Jacobi1834}. In fact, Jacobi applied it to real symmetric
matrices exactly in the way we will use it here.

\subsection{Analytic expressions for the eigenvectors}

We now calculate the eigenvectors of $\mathcal{H}$. 
If $\epsilon_i$ are the eigenvalues of $\mathcal{H}$, then the $j$-th components $v_{i,j}$ of the corresponding normalized eigenvectors $\bm{v}_i$
are given by \cite{Denton_2021,Jacobi1834}
\be
v_{i,j}^2 = \frac{P_j (\epsilon_i)}{P_\mathcal{H}' (\epsilon_i)},
\label{Jacobi}
\ee
where $P_\mathcal{H} (\epsilon) =  \det (\epsilon I - \mathcal{H} )$ is the characteristic polynomial and $P_\mathcal{H}' (\epsilon)$ is its derivative with respect to $\epsilon$. Further, $P_j (\epsilon)$
is the characteristic polynomial of the matrix $\epsilon I - \mathcal{H}$ in which row and column $j$ are removed.
The right hand side of this expression is evaluated in Appendix~\ref{app:vij:coeff} yielding
the following analytic expression for the squared coefficients of eigenvector $\bm{v}_i$ with eigenvalue $\epsilon_i$,
\begin{align}
\begin{split}
v_{i,1}^2 &= \frac{(( \sqrt{3} + U)\, \epsilon_i - \epsilon_i^2 + 6 )^2}{12 \,(9 + U \epsilon_i )}, \\
v_{i,2}^2 &=  \frac{((  \sqrt{3} -U ) \, \epsilon_i + \epsilon_i^2  - 6)^2}{12 \,(9 + U \epsilon_i )}, \\
v_{i,3}^2 &= \frac{3}{9 + U \epsilon_i}.
\end{split}
\label{v2_coeffs}
\end{align}
The denominator term satisfies $9 +  U \epsilon_i > 3$ for any value of $U$ and the numerators are always strictly positive.
The expressions above allow us to determine the coefficients up to a sign.  In the gauge where we choose $v_{i,3} >0$, we find that the exact normalized eigenvectors $\bm{v}_i$ are given by
\be
\label{eq:vij}
\bm{v}_i = \frac{1}{2\sqrt{3 (9 + U \epsilon_i)}} 
\begin{pmatrix}
( \sqrt{3} + U)\, \epsilon_i - \epsilon_i^2 + 6 \\
(  \sqrt{3} -U ) \, \epsilon_i + \epsilon_i^2  - 6  \\
6
\end{pmatrix}.
\ee
 The proof that $\bm{v}_i$ is an exact eigenvector with eigenvalue $\epsilon_i$ consists of a direct calculation 
 that verifies 
 $ (\mathcal{H}  - \epsilon_i I ) \bm{v}_i =0 $
and is carried out in Appendix~\ref{app:vij:verif}.

\begin{figure}
    \centering
    \includegraphics[width=\linewidth]{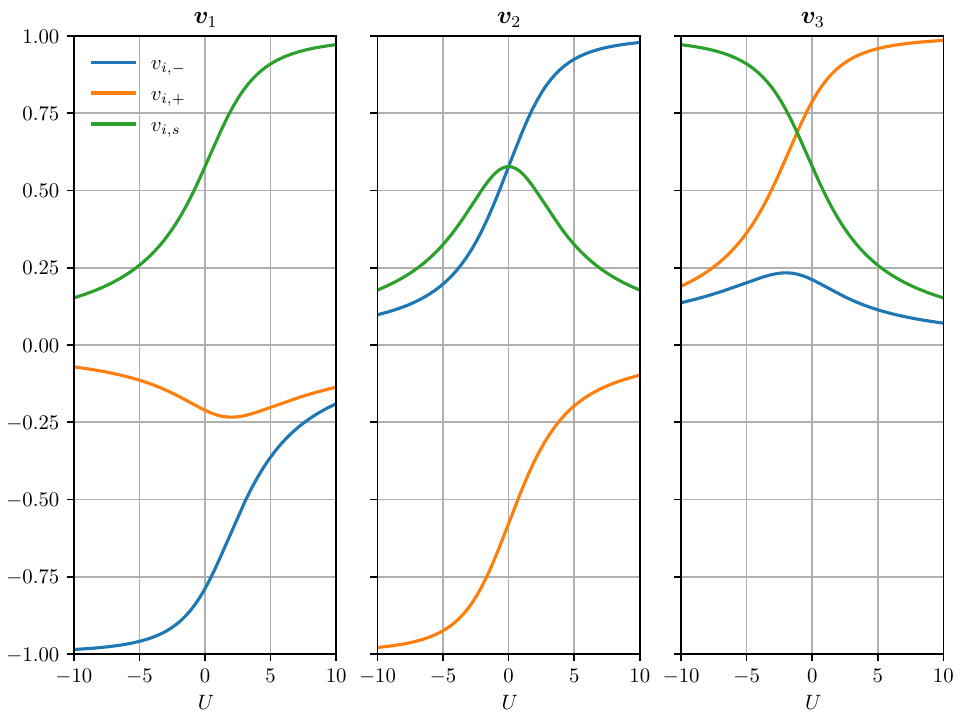}
    \caption{Values of the components of the vectors $\bm{v}_i$ as a function of $U$, where $\bm{v}_1$ represents the ground state
    (leftmost panel).
    The blue and orange curve represent coefficients of the doubly occupied states $d_\pm$ and $\mathcal{J} d_\pm$,
    whereas the green curves represent the coefficients of the singly-occupied states $s$ and $\mathcal{J} s$.
    We clearly see that $v_{i,+}(-U)=-v_{4-i,-} (U)$ and $v_{i,s} (-U)=v_{4-i,s}(U)$.}
    \label{fig:vij}
\end{figure}

\begin{figure}
    \centering
    \includegraphics[width=1.0\linewidth]{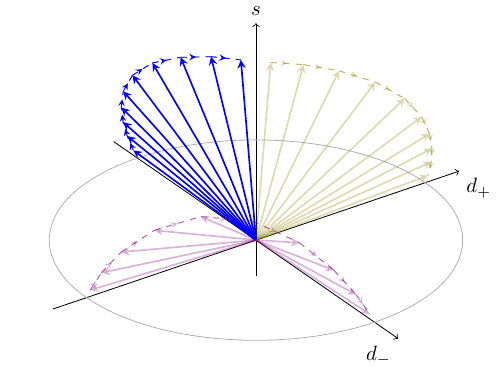}
    \caption{
    The eigenvectors $\bm{v}_i$ with respect to the $(d_-,d_+,s)$
    basis (and equivalently with respect to the $(\mathcal{J}d_-,\mathcal{J}d_+,\mathcal{J}s)$-basis) depicted for the ten values of $U$ in the 
    set $U \in \pm \{ 0.82,2.65,\allowbreak 5.20,\allowbreak 10.20,\allowbreak 32.81\}$. The ground state vector $\bm{v}_1$ is
    depicted in blue, while the excited states $\bm{v}_2$ and $\bm{v}_3$ are depicted in pink and olive respectively; the direction of increasing $U$ is indicated by small arrows. We see that the ground state (blue) moves from a doubly occupied $d_-$ state to a singly occupied $s$-state when changing the interaction $U$ from a large negative to a large  positive value. The values of the individual components can also be read from Fig.~\ref{fig:vij}.}
    \label{fig:HSP}
\end{figure}

For a physical interpretation it will now be convenient to relabel the
components of the vector $\bm{v}_i$ such that $\bm{v}_i=(v_{i,-},v_{i,+},v_{i,s})$
with respect to the basis $d_-,d_+,s$ and their $\mathcal{J}$-rotated equivalents. Then the six $U$-dependent eigenvectors
of our original $9 \times 9$ Hamiltonian matrix come in doubly degenerate pairs $\Psi_i$ and $\mathcal{J}\Psi_i$ with the explicit forms
\begin{align}
    \begin{split}
        \Psi_i &= v_{i,-} \,d_-+v_{i,+} \,d_++v_{i,s} \,s, \\
        \mathcal{J}\Psi_i &= v_{i,-}\,\mathcal{J}d_-+v_{i,+} \, \mathcal{J}d_++v_{i,s} \,\mathcal{J}s,
    \end{split}
    \label{Psi_i}
\end{align}
with their eigenenergies given by Eq.~\eqref{eq:calHepsilon}. 
We thus obtained a fully analytic result: the basis vectors $d_\mp$ are given by Eqs.~\eqref{eq:dm} and \eqref{eq:dp}, $s$ by Eq.~\eqref{eq:s}, and their $\mathcal{J}$-transformed counterparts by Eq.~\eqref{eq:Jdmin}, while the expansion coefficients $v_{i,j}$ can be read off from Eq.~\eqref{eq:vij}.
We further see from these expressions that
\be
v_{i,+} (U) = - v_{4-i,-} (-U), \quad v_{i,s} (U) = v_{4-i,s} (-U),
\label{vij_symmetries}
\ee
as follows from the relation $\epsilon_i (-U)=-\epsilon_{4-i}(U)$.
The eigenvector
coefficients of the vectors $\bm{v}_i$ are displayed in Fig.~\ref{fig:vij}, whereas the vectors themselves are depicted in Fig.~\ref{fig:HSP}. From these figures
we clearly see that the ground state has mainly a  
$d_-$ component for large negative $U$ and
mainly an $s$-component for large positive $U$, since repulsions disfavor double occupations.
The symmetries of Eq.~\eqref{vij_symmetries} are clearly visible in Fig.~\ref{fig:vij}.

Having obtained analytic expressions for the eigenvectors, we will use them to calculate density expectation values. An important
new ingredient of the analysis will be the \emph{radius of the circular degeneracy
region} in density space. 

\section{Densities and the degeneracy region}
\label{sec:deg-reg}

\subsection{Density domain and degeneracy region}

Let $\hat{\rho}=(\hat{\rho}_1,\hat{\rho}_2,\hat{\rho}_3)$ be the vector of density operators of our system.
Then for a state $\Phi$ we define its density as the expectation value of $\hat\rho$,
\begin{equation}
    \rho ( \Phi) = \langle \Phi | \hat{\rho} |  \Phi \rangle.
\end{equation}
Let us first discuss the density domain of our problem. The densities at each site must satisfy
\begin{equation}
    \rho_1+ \rho_2 + \rho_3 = 3, \quad \quad 0 \leq \rho_i \leq 2.
\end{equation}
The densities thus lie in an affine plane with normal vector $(1,1,1)$ from which
the constraints $\rho_i \in [0,2]$ cut out a hexagonal region with corners that are the
six permutations of $(2,1,0)$. The center of this hexagonal density domain is formed by the equidensity 
$(1,1,1)$. We will now derive that all densities that belong to normalized ground states
in the two-fold degenerate ground-state manifold lie inside a disk centered at $(1,1,1)$ within the hexagon.

Let $\Psi_1$ and $\mathcal{J} \Psi_1$ be the degenerate pair of orthogonal ground states of our problem
that we calculated in Eq.~\eqref{Psi_i} and
form the rotated state
\begin{equation}
    \Phi_{\theta} = \cos \theta \, \Psi_1 + \sin \theta \, \mathcal{J} \Psi_1.
\end{equation}
Then we can
calculate that the density expectation value of $\Phi_{\theta}$ is
\begin{align}
   \rho (\Phi_\theta) = \bar{\rho} + a \cos 2\theta + b \sin 2\theta,
   \label{ellipse}
\end{align}
where $\bar{\rho}$, $a$, and $b$ are vectors given by
\begin{align}
    \bar{\rho} &= \frac{1}{2} ( \rho (\Psi_1) + \rho (\mathcal{J} \Psi_1 )),\\
    a &= \frac{1}{2} ( \rho (\Psi_1) - \rho (\mathcal{J} \Psi_1 )), \\
    b &= \langle \Psi_1 | \hat{\rho} | \mathcal{J} \Psi_1 \rangle.
\end{align}
The expression Eq.~\eqref{ellipse} describes an ellipse with center $\bar{\rho}$ and
conjugate semi-diameters $a$ and $b$,
and it gives the set of all degenerate ground-state densities coming from real wave functions. For the special case of our system, it turns out that
this ellipse is a circle, since $a$ and $b$ have equal length and are orthogonal, which
is a consequence of the symmetry of our problem (this can also be proven more formally from the
properties and definition of the $\mathcal{J}$ operator). Densities in the interior of this circle also
correspond to degenerate ground states but involve combinations of $\Psi_1$ and $\mathcal{J}\Psi_1$
with complex coefficients,
as is discussed in more detail in Ref.~\cite{Penz2023geometryof}. The circle with its interior
is called a {\em degeneracy region}~\cite{GraphDFT,Penz2023geometryof,Penz2024-Perspective}
and we will refer to it as the \emph{degeneracy disk} here.
The radius $|a|=|b|$ of the degeneracy disk depends on $U$ and will be denoted by $r_D (U)$.
In our case, the center of the disk is located at $\bar{\rho}=(1,1,1)$ and its radius, calculated in Appendix~\ref{app:densities} (where for completeness we also present the degeneracy radii for excited state subspaces), is
\begin{equation}\begin{aligned}
    r_D (U) &= \frac{1}{2} | \rho (\Psi_1) - \rho (\mathcal{J} \Psi_1 ) |\\
    &= \left|\frac{2\sqrt{6}\left(U+\sqrt{27+U^2}\cos\left(\varphi (U)+\frac{2\pi }{3}\right)\right)}{(27+U^2)\left(1+2\cos\left(2\varphi (U)+\frac{4\pi }{3}\right)\right)}\right|,
    \label{r_D_eq}
\end{aligned}\end{equation}
where $\varphi (U)$ was defined in Eq.~\eqref{varphi_U}.
For the non-interacting system we have $r_D (0)=1/\sqrt{6}$ and in general $r_D(U)$ ranges from $0$ when $U \rightarrow \infty$ 
to $1/\sqrt{2}$ when $U \rightarrow -\infty$. So repulsive two-body interactions (the usual case) shrink the degeneracy disk compared to the non-interacting system, whereas attractive interactions expand it.

\begin{figure}
    \centering
    \includegraphics[width=\linewidth]{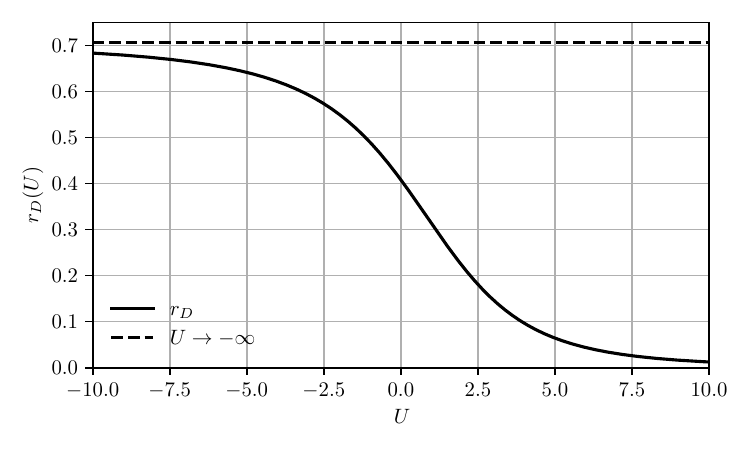}
    \caption{Radius of ground-state degeneracy region as a function of $U$. Dashed line shows the value $1/\sqrt{2}$ of the $U\rightarrow-\infty$ limit.}
    \label{fig:rD_vs_U}
\end{figure}

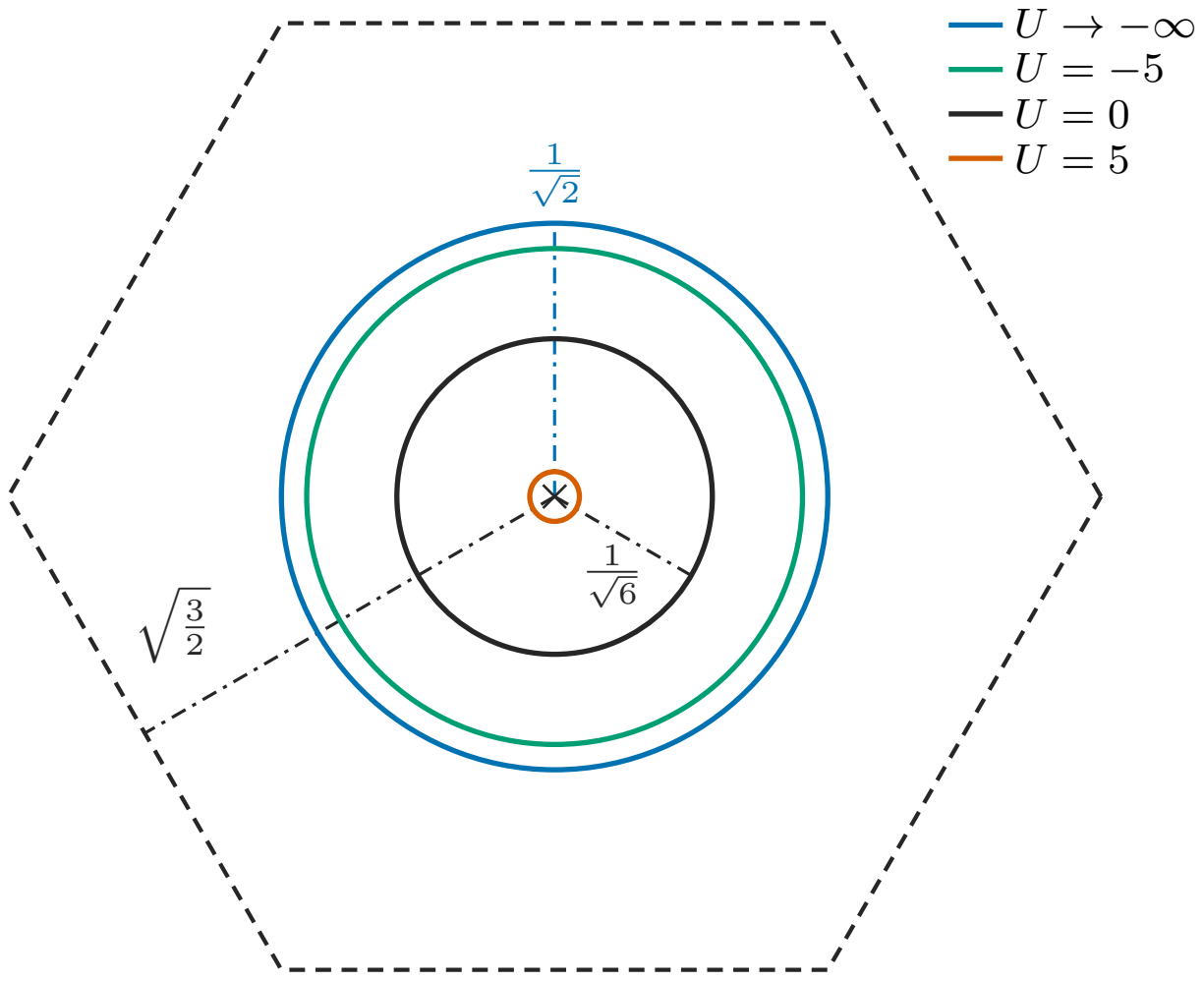
\begin{figure}
    \centering
    \begin{tikzpicture}[x=2.6cm,y=2.6cm]
      \pgfmathsetmacro{\rMinf}{1/sqrt(2)}   
      \pgfmathsetmacro{\rNeg}{0.6416}        
      \pgfmathsetmacro{\rZero}{1/sqrt(6)}   
      \pgfmathsetmacro{\rPos}{0.0643}        
      \pgfmathsetmacro{\apo}{sqrt(3/2)}     
      \pgfmathsetmacro{\Rhex}{sqrt(2)}      
     
      \draw[boundary] (0:\Rhex) \foreach \a in {60,120,...,300} { -- (\a:\Rhex) } -- cycle;
     
      \draw[guide, Uminf] (0,0) -- (90:\rMinf);
      \draw[guide, Uzero] (0,0) -- (-30:\rZero);
      \draw[guide, Uzero] (0,0) -- (210:\apo);
     
      \draw[curve, Uminf] (0,0) circle (\rMinf);
      \draw[curve, Uneg]  (0,0) circle (\rNeg);
      \draw[curve, Uzero] (0,0) circle (\rZero);
      \draw[curve, Upos]  (0,0) circle (\rPos);
      \draw[line width=0.5pt, Uzero] (-0.03,-0.03) -- (0.03,0.03)
                                     (-0.03,0.03) -- (0.03,-0.03);
     
      \node[Uminf, font=\footnotesize, above=0pt] at (90:\rMinf) {$\tfrac{1}{\sqrt{2}}$};
      \node[Uzero, font=\footnotesize, anchor=north, inner sep=1pt]
           at ($(-30:0.45*\rZero)+(-120:0.02)$) {$\tfrac{1}{\sqrt{6}}$};
      \node[Uzero, font=\footnotesize, anchor=south east, inner sep=1pt]
           at ($(210:0.80*\apo)+(120:0.05)$) {$\sqrt{\tfrac{3}{2}}$};
     
      \begin{scope}[shift={(1.02,1.22)}, font=\footnotesize]
        \foreach \c/\t [count=\i from 0] in
            {Uminf/{U\to-\infty}, Uneg/{U=-5}, Uzero/{U=0}, Upos/{U=5}} {
          \draw[curve, \c] (0,-0.115*\i) -- ++(0.14,0);
          \node[anchor=west, inner sep=2pt] at (0.14,-0.115*\i) {$\t$};
        }
      \end{scope}
    \end{tikzpicture}
    \caption{Ground-state degeneracy regions in density space for different values of $U$.}
    \label{fig:rDregions}
\end{figure}

Figure~\ref{fig:rD_vs_U} shows the radius of the ground-state degeneracy region as a function of $U$ and Fig.~\ref{fig:rDregions} shows the disk-shaped degeneracy regions inside the hexagonal density domain.

\subsection{Approaching the degeneracy region from the outside: the perturbed triangle}
\label{sec:perturbation_theory}

In this section, we give a discussion of the Hubbard triangle where we add a non-zero potential $w$ on one of the corners of
the triangle. The potential will lift the degeneracy and thus the ground-state density $\rho(U,w)$ of the perturbed system will lie outside the degeneracy disk. When we let the potential $w$ approach zero, the density $\rho(U,w)$ approaches the degeneracy disk from the outside and, depending on the sign of $w$, lands on one of two opposing points on the boundary of the degeneracy region. This has implications for the KS treatment in the case $U >0$, discussed in Section~\ref{sec:entering}, as the radius of KS degeneracy region is then larger than that
of the interacting system. It follows that when $w \rightarrow 0$, the density $\rho (U,w)$ first enters the degeneracy region of the KS system before it lands on the boundary of the degeneracy disk of the interacting system. This yields a situation in which the interacting system
has a non-degenerate ground state while the KS system is degenerate, for a whole range of potentials $w$. We will derive a
number of results for the interacting system that will be of use later.

As stated, we consider the perturbed Hamiltonian
\be
H_w = H + w \, \hat{\rho}_3 ,
\ee
where we add a perturbation on site 3. 
Let $\mathcal{S}_{12}$ be the symmetry operation
that swaps sites 1 and 2. Then for the eigenvectors we have constructed in Appendix~\ref{app:Heigs}, we have
\be
\mathcal{S}_{12} d_\pm = - d_\pm,  \mathcal{S}_{12} s = -s, \mathcal{S}_{12} \mathcal{J} d_\pm  = \mathcal{J} d_\pm, \mathcal{S}_{12}  \mathcal{J}s =  \mathcal{J} s,
\ee
so our basis vectors are either even or odd under $\mathcal{S}_{12}$.
For the two degenerate vectors $d_1$ and $d_2$ with eigenvalue $U$ we have
\be
\mathcal{S}_{12} d_1 =  -d_2, \qquad \mathcal{S}_{12} d_2 =  -d_1.
\ee
We can make even and odd combinations of them under the swap operation,
\be
d_o = \frac{1}{\sqrt{2}} ( d_1 + d_2 ), \quad d_e = \frac{1}{\sqrt{2}} ( d_1 - d_2 ) ,
\ee
such that $\mathcal{S}_{12} d_o = -d_o$ and $\mathcal{S}_{12} d_e = d_e$.
Then all basis functions can be categorized as either even or odd under $\mathcal{S}_{12}$ and the Hamiltonian blocks into even and odd subspaces.
With respect to
the basis 
$(d_-, d_+, s, d_o, \mathcal{J} d_-, \mathcal{J} d_+, \mathcal{J} s, d_e, s_0)$ we get
\be
H_w = \mathcal{H}_o (U,w) \oplus \mathcal{H}_e (U,w) \oplus (w),
\ee
where
\be
\mathcal{H}_{e/o} (U,w) = \mathcal{H} (U) \oplus (U) + w \left( I + \frac{1}{\sqrt{3}} M_{e/o} \right)
\ee
and
\begin{equation}
	M_{e/o} = \begin{pmatrix} \tau & 0 & 0 & -\tau \\ 0 & -\tau & 0 & 1 \\ 0 & 0 & 0 & 0 \\ -\tau & 1 & 0 & 0 \end{pmatrix}.
\end{equation}
We set $\tau=1$ for the even states and $\tau=-1$ for the odd states.
So the Hamiltonian blocks into an odd $4 \times 4$ block $\mathcal{H}_o (U,w)$, 
an even $4 \times 4$ block $\mathcal{H}_e (U,w)$ and a single odd $1 \times 1$ block
spanned by $s_0$ (which is an eigenfunction of $\hat{\rho}_3$).

The ground state in the odd and even sectors can be calculated for small $U$ and $w$ values
in perturbation theory using the $4 \times 4$ block Hamiltonians $\mathcal{H}_{e/o}$. To fourth order we have
\begin{align}
&E_e (U,w) = -3 + \frac{2U}{3} + \frac{4w}{3} - \frac{U^2}{18} - \frac{2w^2}{27} - \frac{2Uw}{27} \nonumber \\
&- \frac{U^3}{243} + \frac{2w^3}{243} - \frac{U^2w}{162} + \frac{Uw^2}{81}+ \frac{U^4}{1944} \nonumber \\
& + \frac{4U^3w}{2187} + \frac{7U^2w^2}{4374} + \frac{4Uw^3}{2187} + \frac{2w^4}{2187}+ \ldots \label{eq:E_e}
	\\
&E_o (U,w) = -3 + \frac{2U}{3} + \frac{2w}{3} - \frac{U^2}{18} - \frac{4w^2}{27} + \frac{2Uw}{27} \nonumber \\
&- \frac{U^3}{243} + \frac{4w^3}{243} + \frac{U^2w}{162} + \frac{5Uw^2}{243}+ \frac{U^4}{1944} \nonumber \\
& - \frac{4U^3w}{2187} + \frac{7U^2w^2}{1458} - \frac{28Uw^3}{2187} + \frac{4w^4}{2187} + \ldots \label{eq:E_o}
\end{align}
At first order in $w$, we see that $E_e < E_o$ for $w < 0$ and $E_o < E_e$ for $w >0$, and thus the ground state symmetry changes from even to odd when $w$ crosses the origin in the positive direction. We can also check that for $w=0$ these expressions correspond to the expansion of $\epsilon_1 (U)$ in powers of $U$.

Let us now consider the ground-state density. Due to the symmetry
$\rho_1 (U,w)= \rho_2 (U,w)$
we have
$3=\rho_1+ \rho_2 + \rho_3 = 2 \rho_1 + \rho_3$
and thus
\be
\rho (U,w) = ( \tfrac{3}{2} - \tfrac{1}{2} \rho_3 (U,w), \tfrac{3}{2} - \tfrac{1}{2} \rho_3 (U,w), \rho_3 (U,w)).
\ee
If we parametrize $\rho_3$ as 
\be\label{eq:def-ell}
\rho_3 (U,w) =1 + \frac{2 \ell (U,w)}{\sqrt{6}}
\ee
we can write
\begin{equation}
\rho (U,w) = (1,1,1) +  \ell (U,w) \, e,
\label{ell_def2}
\end{equation}
where $e =  \frac{1}{\sqrt{6}}( -1,-1, 2)$ is a vector of unit length and $\ell(U,w)$ is a length parameter. Since $(1,1,1)$ is the center of the degeneracy region
we have $|\ell(U,w)|\geq r_D (U)$ and
$|\ell(U,0)|=r_D (U)$ is the radius of the degeneracy region at $w=0$.
Thus in the limit $w \rightarrow 0$ we have $\ell(U,0)=\pm r_D (U)$, where the sign prefactor is given by $-\textrm{sign} (w)$ when we let $w\rightarrow 0$. So $\rho (U,w)$ approaches 
the density region from two opposite sides, depending on the sign of $w$.
The densities $\rho_{e}$ and $\rho_{o}$ for $w\neq 0$ are thus located
on opposite sides of the degeneracy disk, and become disk boundary points in the limit $w \rightarrow 0$. (See also Fig.~\ref{fig:paths} and the related discussion in Section~\ref{sec:entering}.)

For small values of $w$ and $U$, the even and odd densities can be calculated perturbatively from the energies of Eqs.~\eqref{eq:E_e} and \eqref{eq:E_o}: by the Hellmann--Feynman theorem the third components are $\rho_{e/o,3} = \partial E_{e/o}/\partial w$, which we give to third order as the other components are determined by it:
\begin{align}
    &\rho_{e,3}(U, w) = \frac{4}{3} - \frac{2U}{27} - \frac{4w}{27} - \frac{U^2}{162} + \frac{2w^2}{81}  \nonumber \\
    &+ \frac{2Uw}{81}+ \frac{4U^3}{2187} + \frac{7U^2w}{2187} + \frac{4Uw^2}{729} + \frac{8w^3}{2187} +\ldots \\
    &\rho_{o,3}(U, w)  = \frac{2}{3} + \frac{2U}{27} - \frac{8w}{27} + \frac{U^2}{162} + \frac{4w^2}{81}  \nonumber \\
    &+ \frac{10Uw}{243}- \frac{4U^3}{2187} + \frac{7U^2w}{729} - \frac{28Uw^2}{729} + \frac{16w^3}{2187} + \ldots
\end{align}
In Section~\ref{sec:entering}, we determine for which values of $w$ the density $\rho(U,w)$ enters the KS degeneracy region.

Finally, for later reference, we analyze the perturbed triangle for the KS case $U=0$. In this case we can get analytical
expressions for the ground state densities as shown in Appendix \ref{Perturbed-triangle}. 
We find that the densities for the even and odd state for $U=0$ are given by
\begin{align}
\rho_e (0,w)&= (1,1,1) + \frac{\sqrt{6}}{4} \left(1 - \frac{w+1}{\sqrt{(w+1)^{2}+8}} \right) e ,
\label{rho_e_w}\\
\rho_o (0,w) &= (1,1,1) - \frac{\sqrt{6}}{2} \frac{w+1}{\sqrt{(w+1)^{2}+8}}  \, e.
\label{rho_o_w}
\end{align}
The even state density is the ground-state density for $w<0$ while the odd state density is ground state for $w>0$.
For $w>0$ the density $\rho_e$ lies inside the degeneracy region, while for $-2 \leq w<0$ it is $\rho_o$. These cases correspond to non-aufbau excited Slater determinants. 

\section{Application to lattice DFT}
\label{sec:DFT}

\subsection{Defining equations}

We will use the analytic results for the Hubbard triangle to study exact density functionals in the context of lattice DFT. 
The goal is to describe
Hubbard systems with Hamiltonian like in Eq.~\eqref{eq:Hubbard-H}, but also including site potentials,
\be
H = T + W + V,\quad
V = \sum_{i,\sigma} v_i \,\hat{\rho}_{i,\sigma}.
\ee
A central object of DFT is the pure-state constrained-search functional~\cite{percus1978,Levy79}, which for a general Hubbard system reads
\be
\tilde F_U (\rho) = \min_{\Psi \mapsto \rho} \langle \Psi | T + W | \Psi \rangle.
\ee
Here, we minimize over all wave functions yielding a given density, and 
where $T$ describes the kinetic energy and $W$ the on-site two-body interaction, containing the interaction strength $U$.
Alternatively, we can consider the ensemble generalization~\cite{Lieb1983}
\be
F_U (\rho) = \min_{\Gamma \mapsto \rho} \tr \{ \Gamma ( T + W)  \},
\ee
where minimization is over all $N$-body density matrices $\Gamma$ that have density $\rho$. This minimum is always attained since the search space is compact.
As noted before, there are cases where a density is ensemble $v$-representable but not pure-state $v$-representable. The advantage of the ensemble functional is that it is convex and lower semicontinuous. As such, any local minimizer is also a global minimizer.
For the Hubbard triangle system
these functionals coincide and so we will henceforth use the same notation for both functionals.
The ground state energy of a system with an external potential
$v=(v_1, \ldots, v_M)$ on $M$ sites is then given by
\be
E(v) = \min_{\rho} \left\{ F_U (\rho) + \sum_{i=1}^M \rho_i v_i \right\},
\ee
where we minimize over all $\rho$ in the density domain. While $F_U(\rho)$ is not differentiable in general, leading to counterexamples to a purported Hohenberg--Kohn theorem in lattice systems~\cite{GraphDFT}, it is in the case of the Hubbard triangle. This follows because here there is only a single degeneracy region, while a non-differentiable functional (with multiple potentials mapping to the same ground-state density) only occurs where degeneracy regions touch each other or the boundary of the density domain~\cite{Penz2023geometryof}. Using differentiability, the minimizing density is then found by solving the equations
\be
v_i = - \frac{\partial F_U (\rho)}{\partial \rho_i}.
\ee
Variation is restricted to the plane $\sum_i \rho_i=N$, where $N$ is the number of particles.
In DFT, the minimization procedure is usually cast into the form of a KS scheme, in which a non-interacting system
is introduced from which the density of the interacting system is calculated. Let $F_0 (\rho)$ be the functional
$F_U (\rho)$ evaluated for the case of $U=0$ (this functional is often designated by $T_\s (\rho)$ in the DFT literature).
We further define the KS potential $v_\s$ for a density $\rho$ by
\be
v_{\s,i} (\rho)= - \frac{\partial F_0 (\rho)}{\partial \rho_i}.
\ee
From the definition above, we see that this is the potential that
produces density $\rho$ as a ground-state density when used in a non-interacting Hamiltonian $H_\s = T + V_\s$.  
Let us further define the Hartree-exchange-correlation functional $E_\Hxc (\rho)$ and potential $v_\Hxc (\rho)$ as
\be
E_\Hxc (\rho) = F_U (\rho) - F_0 (\rho), \quad v_{\Hxc,i} (\rho) = \frac{\partial E_\Hxc (\rho)}{\partial \rho_i}.
\ee
Then it follows that
\be
v_{\s,i} (\rho)= - \frac{\partial}{\partial \rho_i} ( F_U (\rho) - E_\Hxc (\rho) ) = v_i + v_{\Hxc,i} (\rho).
\ee
Since $v_{i}$ is the potential in an interacting system that produces the density $\rho$ and $v_\s (\rho)$ is the potential
in a non-interacting system producing the same density, we can obtain that density by self-consistently solving the following non-interacting equations
which are known as the KS equations,
\begin{align}
\label{eq:small-hs}
h_\s\varphi_i &= \left( h + v + v_{\Hxc} (\rho ) \right) \varphi_i = \epsilon_i \varphi_i,  \\
\rho &= \sum_{i} \mu_i |\varphi_i|^2. 
\end{align}
Here, $\varphi_i$ are the KS orbitals and $\mu_i \in \{0,1,2\}$ are the occupation numbers of the energy level $\epsilon_i$ filled according to aufbau, in which each level
can be maximally filled by one up-spin and one down-spin particle.  
For example, for our Hubbard triangle, we have $\mu_1=2$, $\mu_2=1$, and $\mu_3=0$.
Once we have a good approximation for the $E_\Hxc (\rho)$ functional, we have reduced the interacting problem to a non-interacting one. This is
what makes the KS formalism practical for applications. 

In this work, we will study the functional for the Hubbard triangle and
focus on its exact properties, rather than aiming to derive approximate forms, although we will derive one such approximate form in the large $U$ limit in Section~\ref{sec:SCE}. In cases where a considered functional was not obtained analytically, we calculated them numerically using
a method similar to that of Ref.~\cite{Penz2025}.

\subsection{Exact functionals for the Hubbard triangle}

\begin{figure}
    \centering
    \includegraphics[width=0.9\linewidth]{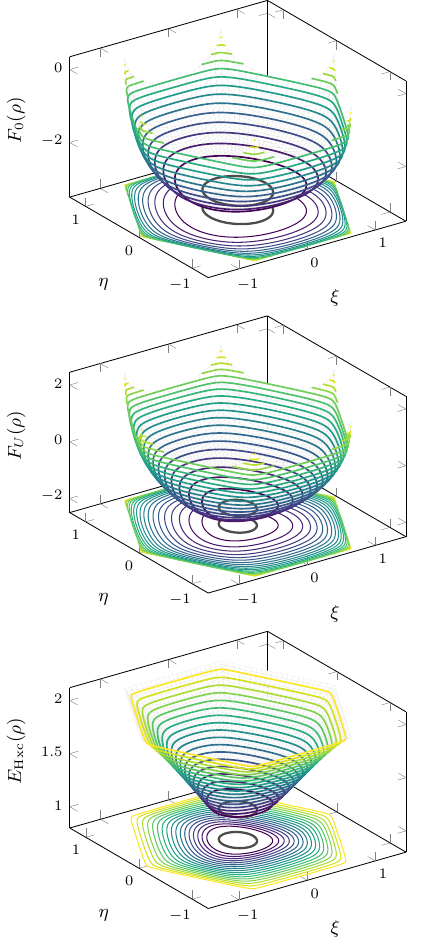}
    \caption{The functions $F_U (\rho)$, $F_0 (\rho)$ and their difference $E_\Hxc (\rho)$ for the case $U=2$. The axes are
    $\xi=(\rho_1-\rho_2)/\sqrt{2}$ and $\eta=(\rho_1+ \rho_2 - 2 \rho_3)/\sqrt{6}$.}
    \label{fig:F_surfaces}
\end{figure}

\begin{figure}
    \centering
    \includegraphics[width=0.8\linewidth]{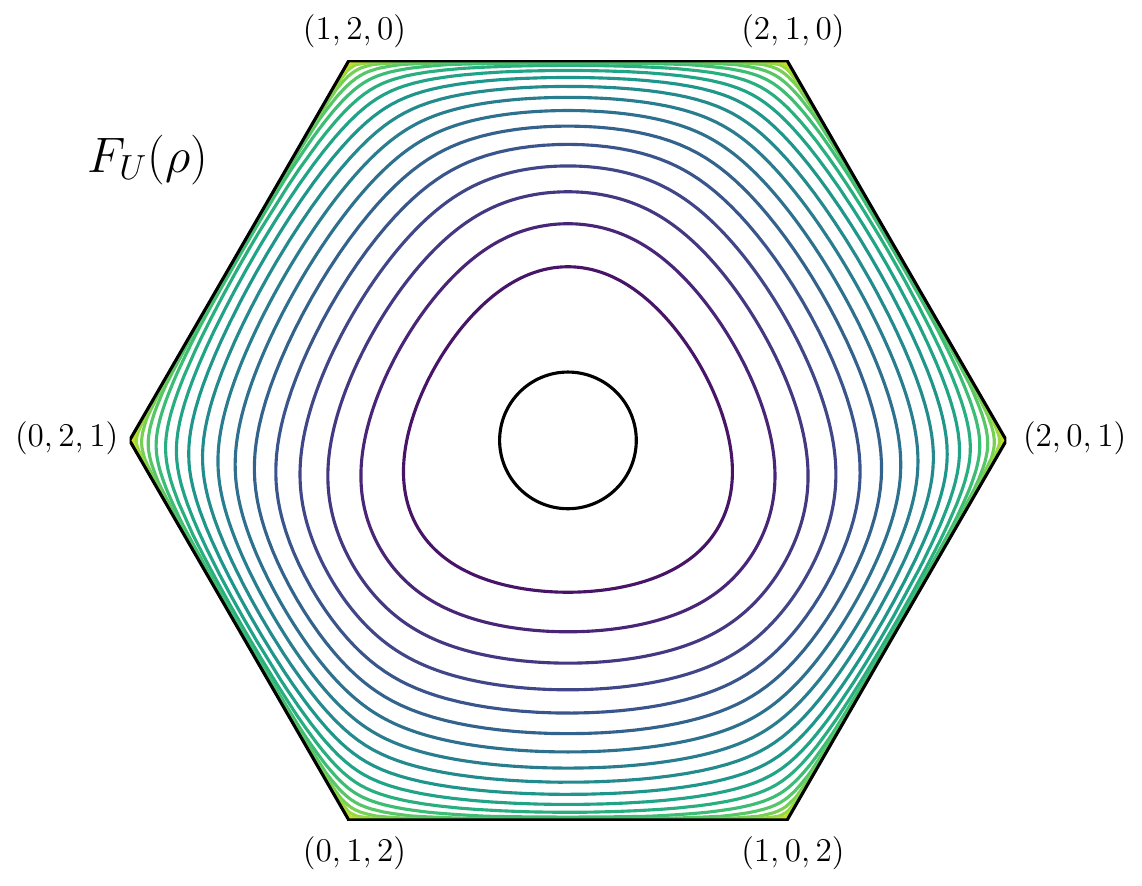}
    \includegraphics[width=0.8\linewidth]{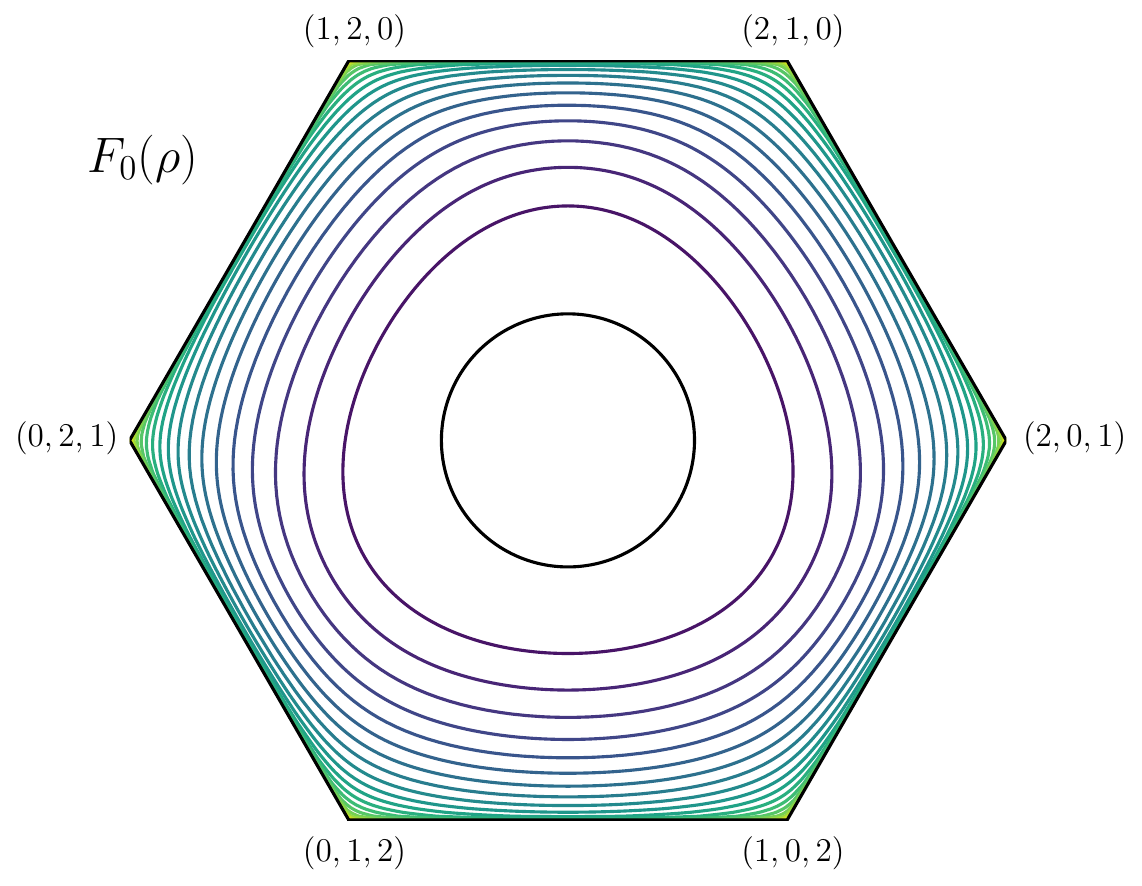}
    \includegraphics[width=0.8\linewidth]{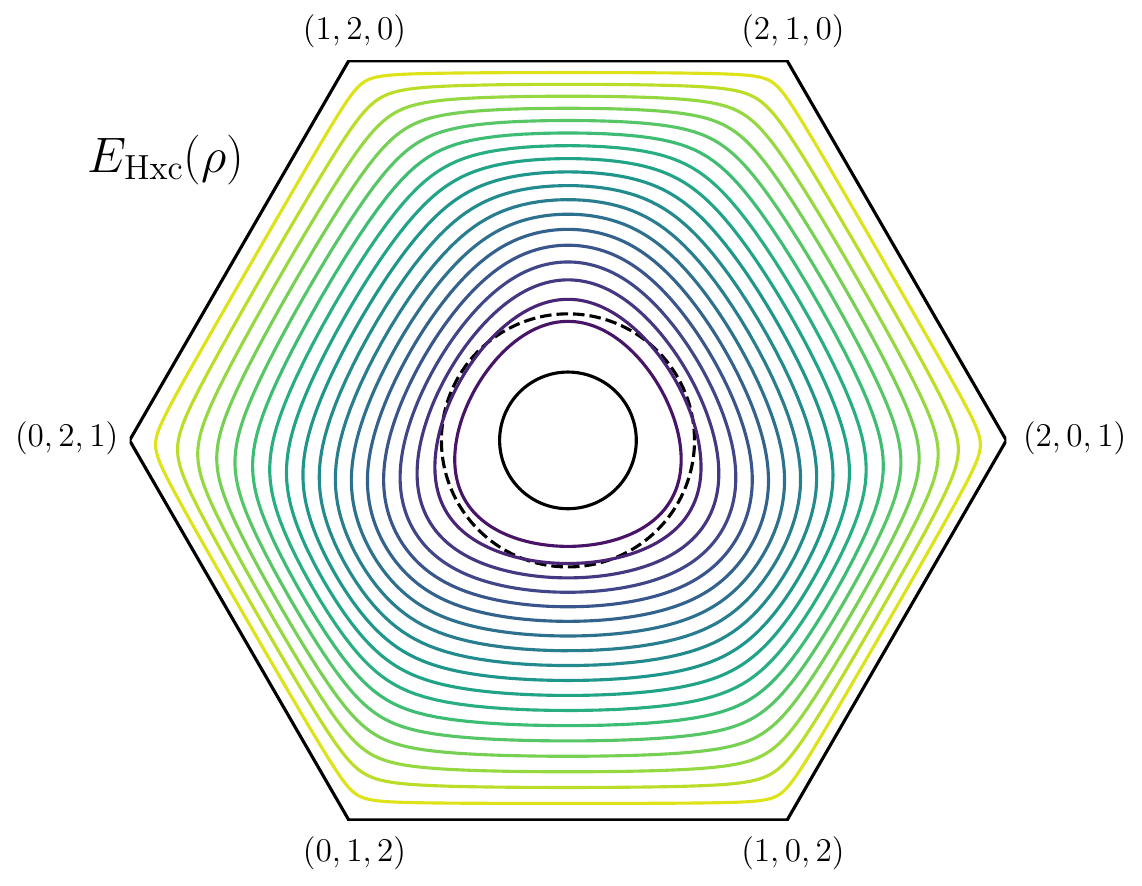}
    \includegraphics[width=\linewidth]{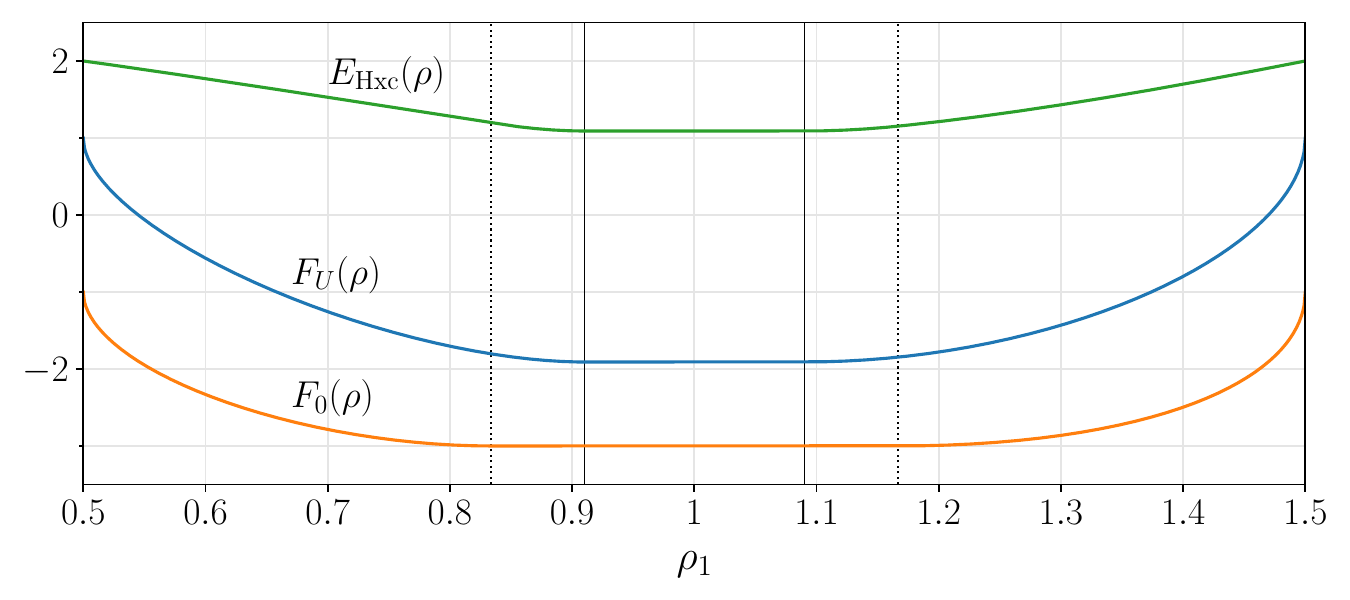}
    \caption{The functions $F_U (\rho)$, $F_0 (\rho)$ and $E_\Hxc (\rho)$ for the case $U=2$ displayed as contour figures and the same functions plotted along the symmetry line $\rho = (\rho_1, \rho_1, 3 - 2\rho_1)$ that connects the edge-midpoints from top to bottom of the hexagon. The radii $r_D(U)$ and $r_D(0)$ are shown as circles in the contour plots, and indicated by vertical solid and dotted lines respectively in the lower plot.}
    \label{fig:F_contours}
\end{figure}

Here, we discuss the main properties of the functionals $F_0 (\rho)$ and $F_U (\rho)$. Inside the KS degeneracy region we simply have $F_0 (\rho)=-3$. However, this functional is also explicitly known along three
symmetry lines in its hexagonal domain which connect edge-midpoints on opposite sides of the hexagon. It is sufficient to
consider one of the lines as the others are related by symmetry. We take the parametrized density
\begin{equation}
    \rho (s) =  \left(1 - \frac{s}{2}, 1- \frac{s}{2}, 1 + s \right)
\end{equation}
that can be generated by applying a potential $w$ on site 3. By analyzing this situation closer, we can derive (see Appendix~\ref{Perturbed-triangle})
\begin{align}
F_0  (\rho (s) ) =
\begin{cases}
s - \sqrt{8} \sqrt{1-s^2} &  s \in  [ -1, -\frac{1}{3}] \\
-3 &   s \in [ -\frac{1}{3}, \frac{1}{3}] \\
-2 +s - \sqrt{8} \sqrt{s (1-s)} & s \in  [ \frac{1}{3}, 1].
\end{cases}
\label{F_0_sym}
\end{align}
The function values for $s \in[-1,-\frac{1}{3}]$ are obtained by applying 
a repulsive potential, whereas the values for $s \in  [ \frac{1}{3}, 1]$ are obtained by applying an attractive potential.
The general form of $F_U (\rho)$, $F_0 (\rho)$, and their difference is displayed in Fig.~\ref{fig:F_surfaces}, while in the bottom panel of Fig.~\ref{fig:F_contours}
we plot the functional along the symmetry line as given by Eq.~\eqref{F_0_sym} for $F_0(\rho)$.

For the case of non-zero interactions the
functional $F_U (\rho)$ is not known analytically
with the exception of its values on the
hexagonal boundary on the domain (see Appendix \ref{app:hex_boundary}). There we find for $s \in [-\frac{1}{2}, \frac{1}{2}]$ that
\begin{align}
    F_U (\tfrac{3}{2}+s,\tfrac{3}{2}-s,0)& = U - \sqrt{1-4 s^2} ,
    \label{FU_boundary1}\\
     F_U (\tfrac{1}{2}+s,\tfrac{1}{2}-s,2)& = U - \sqrt{1-4 s^2} .
     \label{FU_boundary2}
\end{align}     
In particular, the corner values are
$F_U (2,1,0)=U$ and the edge-midpoint values evaluate as
$F_U (\frac{3}{2},\frac{3}{2},0)= F_U (\frac{1}{2},\frac{1}{2},2)=U-1$. These edge-midpoint values agree with Eq.~\eqref{F_0_sym} for $U=0$.
This result is clearly displayed in Fig.~\ref{fig:F_surfaces} for the
functions $F_U (\rho)$ and $F_0 (\rho)$ at the boundary of the hexagon. Generally, the functionals are constant inside their degeneracy disks and approach the hexagon boundary in a square root type fashion, with a diverging derivative indicating that an infinite potential is required to generate a density at the boundary~\cite{schilling2019b,Maciazek2021,Wang2026}.

\subsection{The structure 
of \texorpdfstring{$E_\mathrm{Hxc}$}{E\_Hxc} and its large \texorpdfstring{$U$}{U} limit}
\label{sec:SCE}

The $E_\Hxc$ functional is the difference between $F_U$ and $F_0$. 
We will discuss its properties for the physically more relevant case $U>0$.
In this case $r_D (U) < r_D (0)$ and the interaction degeneracy region is a proper subset of the non-interacting one. It follows that
on the smaller interacting degeneracy region we have $E_\Hxc(\rho)$ constant, then it increases like $F_U(\rho)$ (since $F_0(\rho)$ stays constant) on an annular region between $r_D (U)$ and $r_D (0)$.
At the each radius of a degeneracy region, $r_D (U)$ and $r_D (0)$, the second derivative of the respective functional $F_U(\rho)$ and $F_0(\rho)$ (and with it $E_\Hxc(\rho)$ at both locations) displays a jump discontinuity.
The behavior of $E_\Hxc(\rho)$ is depicted in Fig.~\ref{fig:F_surfaces} and in Fig.~\ref{fig:F_contours}.
From the plots we further see that $E_\Hxc (\rho)$
displays a three-fold symmetry outside the degeneracy disk, approaches an
approximately hexagonal level set towards the boundary of the hexagon
with a distinctive six-fold planar structure, and attains the constant value $U$ on the boundaries of the hexagonal domain.
The planar structure can be explained if we explore the strictly-correlated-electron (SCE) limit of DFT for $U \rightarrow \infty$~\cite{seidl:1999,GoriGiorgi:2009}.
In the SCE limit, the $E_\Hxc(\rho)$ functional equals the constrained-search functional where the Hamiltonian is just $W$,
\begin{equation}\label{eq:defEHxcSCE}
    E_\Hxc^\mathrm{SCE} (\rho) = \min_{\Psi \mapsto \rho} \langle \Psi | W | \Psi \rangle = U \, D(\rho).
\end{equation}
This is the leading term in a large-$U$ expansion of $E_\Hxc (\rho)$.
Here we used the double-occupancy functional defined by
\begin{equation}
    D (\rho) = \min_{\Psi \mapsto \rho} \sum_i\langle \Psi | \hat{\rho}_{i\uparrow} \hat{\rho}_{i \downarrow}  | \Psi \rangle.
\end{equation}
Since 
\begin{align}
    F_U (\rho) &= \min_{\Psi \mapsto \rho} \langle \Psi | T +  W | \Psi \rangle \nonumber \\
    & \geq \min_{\Psi \mapsto \rho} \langle \Psi | T  | \Psi \rangle +
    \min_{\Psi \mapsto \rho} \langle \Psi | W | \Psi \rangle \nonumber \\
    &= F_0 (\rho) + E_\Hxc^\mathrm{SCE} (\rho)
\end{align}
it follows that
\begin{equation}
    E_\Hxc (\rho) \geq E_\Hxc^\mathrm{SCE} (\rho).
\end{equation}
Interestingly, for our model the SCE functional can be calculated
analytically and displays precisely the planar behavior observed
in the numerical results already at $U=2$. To this end, we establish an exact expression for
the double occupancy functional $D (\rho)$.
Since for any state we have the expectation value
\begin{align}
0 \leq \langle (1-\hat{\rho}_{i\uparrow}) (1-\hat{\rho}_{i \downarrow} )\rangle =1 - \langle \hat\rho_i \rangle + \langle 
\hat{\rho}_{i\uparrow} \hat{\rho}_{i \downarrow}  \rangle
\end{align}
and since the double occupancy is itself positive, we have
\begin{equation}
    \langle 
\hat{\rho}_{i\uparrow} \hat{\rho}_{i \downarrow}  \rangle \geq \max ( \rho_i -1 , 0 ).
\label{D_inequality}
\end{equation}
Since further the right-hand side only depends on the density it follows that
\begin{align}
    D (\rho) \geq \sum_i \max ( \rho_i-1 , 0 ).
    \label{D2_inequality}
\end{align}
We show that there are states that yield equality for every density, which turns the above inequality into an
equality. Let us consider the case $\rho_1 \geq \rho_2 \geq \rho_3$ as all other cases follow by permutation.
We consider the subcases $\rho_2 \geq 1$ and $\rho_2 <1$. For $\rho_2 \geq 1$, we can consider the state
\begin{equation}
    \Psi = \sqrt{\rho_1 -1} \, e_{121} + \sqrt{\rho_2 - 1} \, e_{122} + \sqrt{\rho_3} \,\chi,
\end{equation}
where $\chi$ is any state in the singly occupied sector. It is readily seen that this state has density
\begin{align}
(\rho_1-1) (2,1,0) + (\rho_2-1) (1,2,0) + \rho_3 (1,1,1) = \rho,
\end{align}
where we used $\rho_1+\rho_2 + \rho_3=3$. The expectation value of the double occupation operator with the state $\Psi$ is
\begin{equation}
\sum_i \langle \hat{\rho}_{i\uparrow} \hat{\rho}_{i \downarrow}  \rangle = (\rho_1-1) + (\rho_2-1) ,
\end{equation}
which is exactly expression Eq.~\eqref{D2_inequality} for the equality case, since both $\rho_1$ and $\rho_2$ are larger than one and thus $\rho_3 <1$.
For $\rho_2 < 1$ we consider the state
\begin{equation}
    \Psi = \sqrt{1 -\rho_3} \, e_{121} + \sqrt{1-\rho_2} \, e_{131} + \sqrt{2-\rho_1} \,\chi,
\end{equation}
where again $\chi$ is singly occupied. We can again check that
its density expectation value is given by
\begin{align}
(1-\rho_3) (2,1,0) + (1-\rho_2) (2,0,1) + (2-\rho_1) (1,1,1) = \rho \nonumber 
\end{align}
and
\begin{equation}
\sum_i \langle \hat{\rho}_{i\uparrow} \hat{\rho}_{i \downarrow}  \rangle = (1-\rho_3) + (1-\rho_2) =\rho_1 -1,
\end{equation}
which again agrees with Eq.~\eqref{D2_inequality} since $\rho_1 -1>0$ and the other terms are non-positive.
So the inequality bound in Eq.~\eqref{D2_inequality} can be attained for all densities $\rho$, by permutation symmetry, and we thus find the equality
\begin{equation}
     E_\Hxc^\mathrm{SCE} (\rho) = U \sum_i \max ( \rho_i-1 , 0 ).
\end{equation}
Depending on the sign of the $\rho_i-1$, this gives
six linear expressions in six different sectors of the hexagon.
This piecewise affine form of the SCE functional is also the result of a more general statement and follows since the density observables commute with the principal part of the Hamiltonian that is just $W$~\cite[Prop.~5.2(viii)]{wangUnifiedFrameworkFunctional2026}. The same result shows that the functional from Eq.~\eqref{eq:defEHxcSCE} is equivalently given by a constrained search over ensembles.

\begin{figure}
    \centering
    \includegraphics[width=\linewidth]{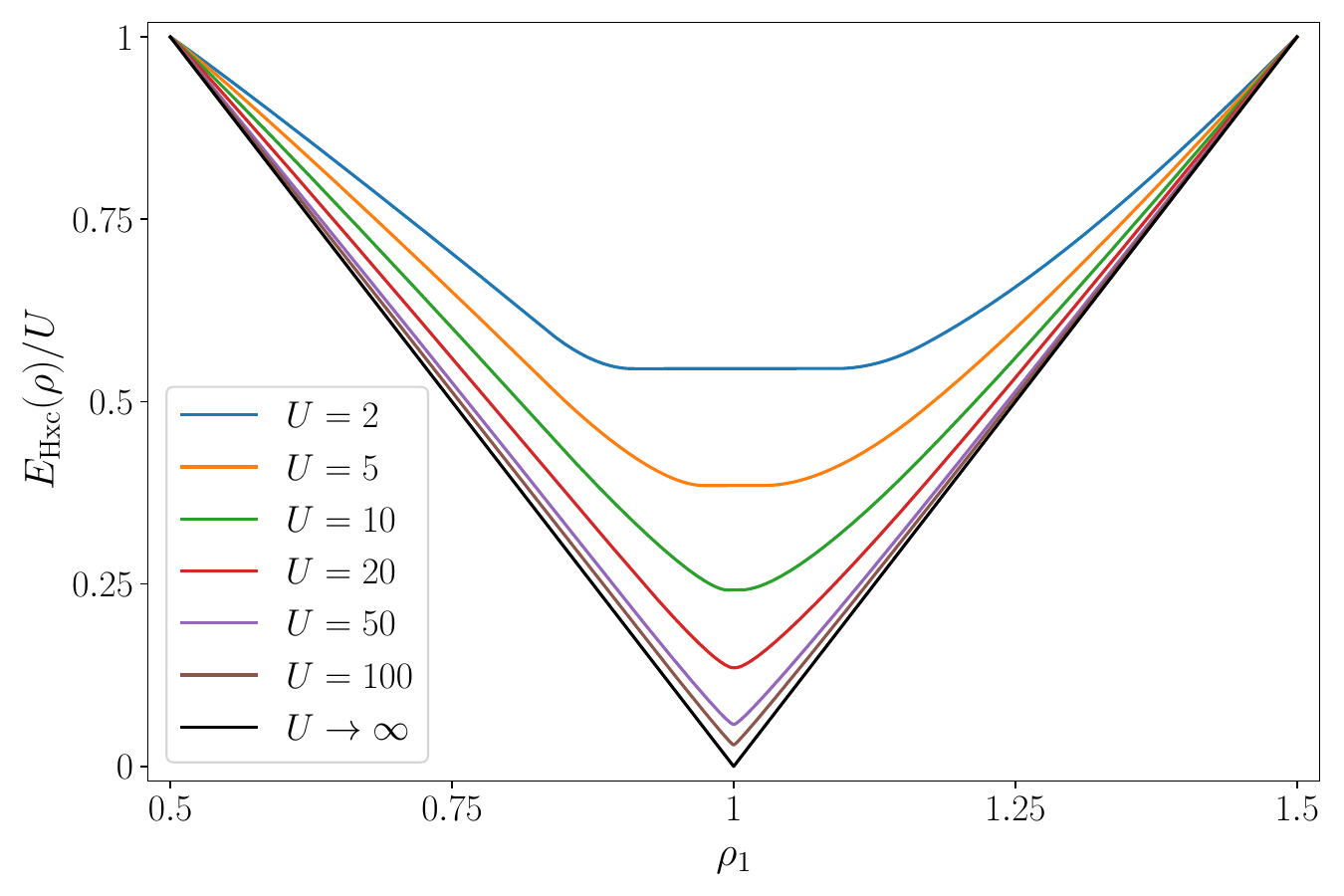}
    \caption{The functions $E_\Hxc (\rho)/U$ for various two-body interaction strengths $U$ as compared to the infinite interaction SCE result ($U \rightarrow \infty$, black curve), along the symmetry line $\rho = (\rho_1, \rho_1, 3-2\rho_1)$.}
    \label{fig:E_Hxc_comparisons}
\end{figure}

In Fig.~\ref{fig:E_Hxc_comparisons} we compare $E_\Hxc (\rho)$ to $E_\Hxc^\mathrm{SCE} (\rho)$
for various values of the two-body interaction strength $U$.
We see that indeed $E_\Hxc(\rho) \geq E_\Hxc^\mathrm{SCE}(\rho)$ and that already the $U=2$ case displays a rather planar behavior of $E_\Hxc (\rho)$
outside the degeneracy disk, albeit with a quite different slope than that of the
infinite interaction limit. In the $U \rightarrow \infty$ limit, the radius $r_D (U)$
of the degeneracy region shrinks to zero and the graph of $E_\Hxc(\rho)$ approaches the
shape of a hexagonal pyramid.
This derivation of $E_\Hxc^\mathrm{SCE}(\rho)$ did not depend upon
the one-body Hamiltonian $h$, and is thus valid for any three-site Hubbard system.
Information about $h$ takes effect in the next order of the large-$U$ expansion of $E_\Hxc (\rho)$.

We finally note that the planar structure of the $E_\Hxc^\mathrm{SCE}(\rho)$ functional gives rise to
jumps in the corresponding $v_\Hxc(\rho)$ potential exactly along the \emph{critical} densities~\cite{wangUnifiedFrameworkFunctional2026}. Those jumps have been found crucial for the description
of Mott physics in other DFT studies on Hubbard systems \cite{Lima:2002,Xianlong2012}.

\subsection{Entering the KS degeneracy region by changing the potential}
\label{sec:entering}

From the exact expressions for the radius of the degeneracy disks we see that various degeneracy
scenarios are possible. For $U < 0$ the degeneracy region of the interacting system is larger than that of the KS system. Any density inside the interacting degeneracy disk but outside the KS degeneracy region will
be represented by a unique KS potential even when the interacting system is degenerate. To which density the
KS iterations converge is then determined by the initial state and the convergence procedure. This is not a practical issue for KS convergence, although it will be hard in general to find approximate functionals that will produce the
degeneracy of the interacting system~\cite{ullrich2002}.

As noted before, the case $U>0$ is the more relevant. Then the interacting degeneracy disk lies within the KS degeneracy disk
and we arrive at the situation that the KS system can be degenerate, even when the interacting system is not.

\begin{figure}
    \centering
    \includegraphics[width=\linewidth]{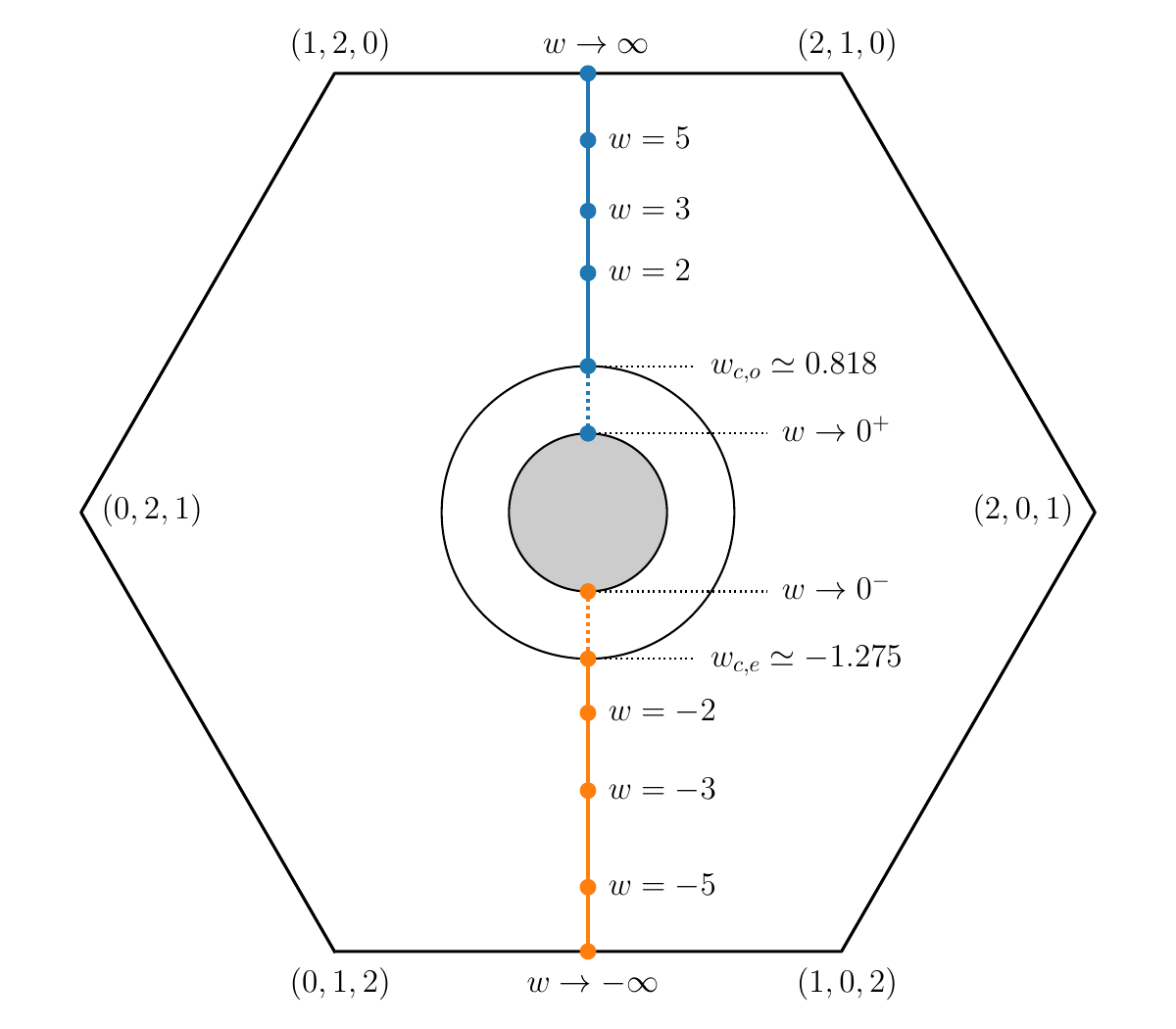}
    \caption{Density paths upon perturbation for $U=2$. For repulsive $w > 0$ (blue) and attractive $w<0$ (orange) the densities approach the degeneracy disk from two sides in the limit $w \rightarrow 0$. At critical values $w_c$ the interacting densities enter the non-interacting (KS) degeneracy region.}
    \label{fig:paths}
\end{figure}

We can now model this situation in detail with the Hubbard triangle. We have seen in Section~\ref{sec:perturbation_theory} that by perturbing the Hubbard triangle for $U >0$ with a potential $w$ on one of the sites, we can create a situation
where in the interacting system we enter the KS degeneracy disk for a continuous range of values $w$. For small $U$, we can make this
range explicit by a calculation using the results derived from perturbation theory in Section~\ref{sec:perturbation_theory}. If $w<0$ then the even state of the perturbed system is the ground state and the critical value $w_c$ for which $\rho (U,w)$ enters the degeneracy disk is given by the condition
$\ell (U,w_c) = r_D (0)$,
with $\ell (U,w_c)$ from Eq.~\eqref{eq:def-ell}.
In view of Eq.~\eqref{ell_def2}, this is equivalent to $\rho_{e,3} (U,w_c)=\rho_{e,3}(0,0)$.
Using the perturbative expansion of $\rho_{e,3}(U,w)$ we can calculate $w_c (U)$
to third order in $U$, which
gives the critical value for the even case
\be
w_{c,e} (U) = -\frac{U}{2} - \frac{U^2}{12} +  \frac{5U^3}{648} + \ldots
\ee
The same procedure can be carried out for $w>0$ in which case the ground state is found in the odd sector and
for which $\ell(U,w_c)=-r_D(0)$. Carrying out the same steps as above we then find
for the odd case
\be
w_{c,o} (U) = \frac{U}{4} + \frac{19U^2}{288} +  \frac{23U^3}{2592} + \ldots
\ee
So collecting our results we see that there is a joint interval given by 
\be
w \in [w_{c,e}(U), 0) \,\cup \, (0,w_{c,o}(U)]
\label{eq:w_interval}
\ee 
for which the KS system is degenerate while the interacting system is non-degenerate. The values of $w$ in the two disjoint intervals
of this set produce ground state densities on opposite sides of the degeneracy disk. The situation is illustrated in Fig.~\ref{fig:paths}, where the blue and orange density paths correspond respectively to positive and negative values of the perturbation $w$ ranging from $\pm\infty$ to zero. Densities on the dotted line segments arise from values of $w$ in the interval from Eq.~\eqref{eq:w_interval} and lie inside the degeneracy region of the non-interacting system.

\begin{figure}
    \centering
    \includegraphics[width=\linewidth]{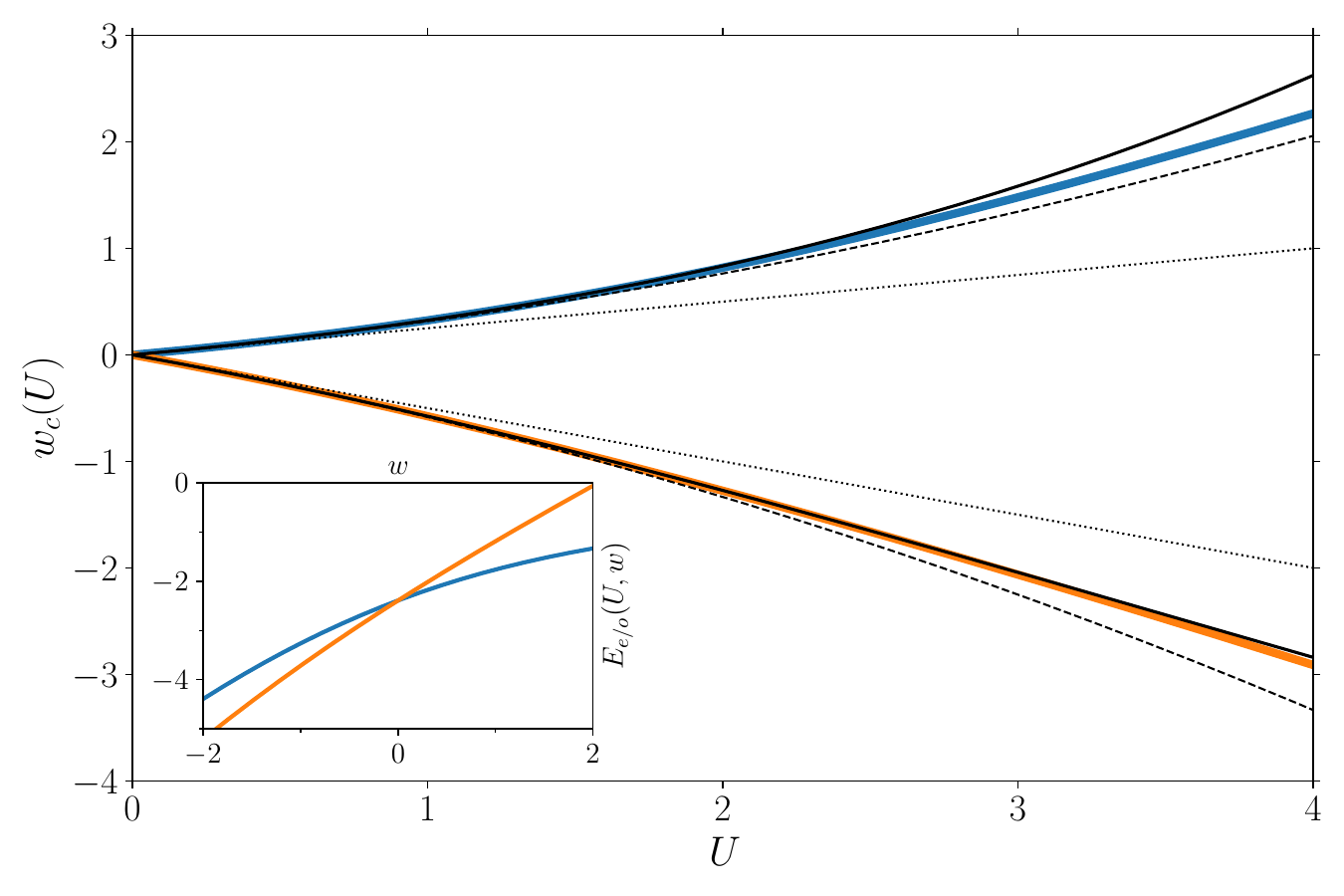}
    \caption{The main plot shows the critical values $w_c(U)$ of the on-site potential as function of $U$. For the values between the upper (blue, odd) and lower (orange, even) curves the ground-state density is located in the KS degeneracy region. The dotted black lines $w_c=-U/2$ and $w_c=U/4$ represent the first order perturbation theory result, whereas the dashed and solid black curves correspond to the results obtained from second and third order perturbation theory respectively. In the inset, the ground state energies $E_{e/o} (U,w)$ in the odd (blue) and orange (even) sectors are plotted as a function of the external potential $w$ at $U=1$. For $w<0$ the even state is ground state of the perturbed system whereas for $w>0$ the odd state is the ground state.}
    \label{fig:w_c}
\end{figure}

In Fig.~\ref{fig:w_c} we compare $w_c (U)$ obtained from a numerical calculation with those obtained above from perturbation theory. We see that our first order result is visually quite accurate up to $U=1$, whereas the third order is accurate up to about $U=2.5$.
The $w_c (U)$ parameter has an analogue in the examples cited in Section~\ref{sec:intro}: the bond distance range of the
$\textrm{H}_2 + \textrm{H}_2$ reaction~\cite{schipper1999}, the nuclear charge range for the beryllium atom~\cite{Morrison2002},
or the bond angle range for the ozone molecule~\cite{Nygaard2013_2}. 
As in these cases, we identified a potential range in the Hubbard triangle for which the KS system will be degenerate while the interacting system is not.
Below we will study the impact of this degeneracy scenario for KS convergence.

\section{Converging the Kohn--Sham equations}
\label{sec:KS}

\subsection{Non-convergence for pure-state iterations and non-aufbau states}

When the density corresponds to a density inside the degeneracy region of the KS system but outside the
degeneracy region of the interacting system, the iteration of the KS equations becomes problematic even when
the interacting system has a well-defined non-degenerate ground state~\cite{Penz2024-Perspective}. We illustrate this issue using the Hubbard triangle model.
Let $v$ be the external potential of interest in the interacting system that leads to a density $\rho_*$ within the degeneracy region of the KS system. We then have
\begin{equation}
    E_\Hxc (\rho_*) =  F_U (\rho_*) - F_0 (\rho_*) = F_U (\rho_*)+3,
\end{equation}
since $F_0 (\rho_*)=-3$ there. The KS potential is
\be
v_\s (\rho_*)_i = v_i + v_\Hxc (\rho_*)_i = v_i + \left.\frac{\partial F_U (\rho)}{\partial \rho_i}\right|_{\rho=\rho_*}
\label{v_s_pot}
\ee
and it follows that
\be
v_i = - \left. \frac{\partial F_U (\rho)}{\partial \rho_i} \right|_{\rho=\rho_*} \quad \Rightarrow \quad v_\s (\rho_*)=0.
\ee 
This shows a problematic feature of straightforward KS iterations. Suppose our initial guess $\rho_1$
for the density iteration is close to $\rho_*$, then $v_\s (\rho_1)$ will be very small but non-zero, since $v_\Hxc (\rho)$ will cancel the given external potential $v$ only for $\rho=\rho_*$ in Eq.~\eqref{v_s_pot}. Consequently,
for this potential in the KS system the evaluated density $\rho_2$ corresponds to a non-degenerate ground state
and will be located {\em outside} the degeneracy region. This shows that KS iterations will never converge
to a density inside the degeneracy region, even if our initial guess is inside it, i.e., a fixed point for the iterations does not exist. 
The convergence proof for the regularized KS scheme~\cite{penz2019guaranteed}, or more precisely its erratum~\cite{penz2020erratum}, takes this into account in that it shows existence of accumulation points inside a possible ground-state degeneracy region instead of a single limit of the KS iteration.

A related practical issue is that it is possible only with complex orbitals to find a KS ground state for a density in a degeneracy region. Real states (modulo trivial complex factors) only produce densities at the boundary of
the degeneracy region and not inside \cite{Penz2023geometryof}. This is problematic for many quantum-chemistry codes that
only use real orbitals.

Let us illustrate this further for the Hubbard triangle.
Since we know that $v_\s=0$ inside the degeneracy disk, the KS orbitals are the
eigenstates of one-body Hamiltonian $h$ and can be chosen to be the real orthogonal orbitals
\begin{align}
\varphi_0 = \frac{1}{\sqrt{3}} (1,1,1),\,
\varphi_1 = \frac{1}{\sqrt{2}} (1,-1,0),\,
\varphi_2 = \frac{1}{\sqrt{6}} (1,1,-2).
\end{align}
The eigenvalues are $\epsilon_0=-2$ for $\varphi_0$, and $\epsilon=1$ for $\varphi_1$ and $\varphi_2$, from which we get $F_0=2 \epsilon_0 + \epsilon=-3$ inside
the degeneracy region. Since $\varphi_1$ and $\varphi_2$ are degenerate, we can make linear combinations of them and stay in the same eigenspace. We define
\be
\varphi_\theta = \cos \theta \, \varphi_1 + \sin \theta \,\varphi_2,
\ee
which is orthogonal to $\varphi_{\theta+\pi/2}$.  The KS state
\begin{equation}
    \Psi_\theta = \varphi_{0,\uparrow} \wedge \varphi_{0,\downarrow} \wedge \varphi_{\theta,\uparrow}
\end{equation}
has density
\begin{equation}
    \rho_\theta = (1,1,1) + \frac{1}{\sqrt{6}} ( \sin 2\theta \,\varphi_1 + \cos 2\theta \,\varphi_2) ,
\end{equation}
which lies on the boundary of the degeneracy disk. The KS state $\Psi_{\theta+\pi/2}$ orthogonal to $\Psi_\theta$
produces a density $\rho_{\theta+\pi/2}$ that lies diametrically opposite on the degeneracy disk.
If we construct the normalized complex orbital
\begin{equation}
    \varphi_{f,\theta} = \sqrt{f} \,\varphi_\theta + \i \sqrt{1-f} \,\varphi_{\theta + \pi/2}
\end{equation}
with $f \in [0,1]$, then the complex KS state
\begin{equation}
    \Psi_{f,\theta} = \varphi_{0,\uparrow} \wedge \varphi_{0,\downarrow} \wedge \varphi_{f,\theta,\uparrow}
\end{equation}
has density
\begin{equation}
    \rho_{f,\theta} = f \, \rho_\theta + (1-f) \, \rho_{\theta+ \pi/2}.
    \label{rho_f}
\end{equation}
This is now a convex combination of two diametrically opposite boundary densities
and thus lies inside the degeneracy region. This is a special case of the segment set
construction outlined in Ref.~\cite{Penz2023geometryof},
in which we showed
that pure-state densities inside degeneracy regions always
come from complex wave functions. This is readily seen for
2-fold degeneracy, where the boundary of the degeneracy region is always an ellipse
(and in our special case here a circle) and then follows also for general degeneracy regions
as they are built out of such ellipses (which come from
2-dimensional subspaces in the degeneracy eigenspace).

If one uses non-aufbau states, one can still represent the density
inside the degeneracy region with real KS Slater determinants.
An example is given by the density $\rho_{o}(0,w)$ of the perturbed triangle (see  Eq.~\eqref{rho_o_w}), which
for $w=-1$ lies exactly at the center of the degeneracy disk. However, it corresponds
to a non-degenerate non-aufbau state and not to a KS ground state.
The existence of such states is presumably one of the reasons that in near-degeneracy situations 
non-converging KS iterations tend to oscillate between aufbau and non-aufbau states, as it is
nicely discussed in \citet{Nygaard2013} (see Fig.~1 there).
The situation is even more problematic for 3-fold and higher degeneracies as then there
can exist densities that are only ensemble-$v$-representable~\cite{Levy1982,Lieb1983}.

With these insights, it makes sense to look instead
for an ensemble solution~\cite{Gould:2026}, since every density in the interior of the density domain
is at least always ensemble $v$-representable and the use of real orbitals is not a restriction anymore. 
This will be the topic of the next section.

\subsection{KS convergence using density-matrix minimization}

In this section, we will describe how we can converge the KS equations using an ensemble method.
In particular we will investigate
the second order ensemble optimization (SOEO) method of Nygaard and Olsen~\cite{Nygaard2013,Nygaard2013_2},
in which the energy functional is minimized with respect to the KS density matrix using a second-order Newton--Raphson optimization~\cite{Nocedal:book}. The method is based on the following
functional of the one-particle density matrix $\gamma$,
\begin{equation}
    E_v[\gamma] = \tr (h \gamma) + v \cdot \rho + E_\Hxc (\rho) ,
\end{equation}
where $\rho=\diag(\gamma)$. Let
\begin{align}
    \mathcal{N} &= \{ \gamma \mid 0 \leq \gamma \leq 2, \tr(\gamma)=N \},\\
    \mathcal{N}_\rho &= \{ \gamma \in \mathcal{N} \mid \diag(\gamma)=\rho \},
\end{align}
then both sets $\mathcal{N}$ and $\mathcal{N}_\rho$ are convex.
From the relation
\begin{equation}\label{eq:F0-from-constraint-set}
    F_0 (\rho) = \min_{\gamma \in \mathcal{N}_\rho} \tr (h \gamma)
\end{equation}
it follows that
\begin{align}
    E(v) &= \min_\rho \left\{ F_0 (\rho) + v \cdot \rho + E_\Hxc (\rho) \right\} \nonumber \\
     &= \min_{\gamma \in \mathcal{N}} E_v [\gamma].
\end{align}
To find the ground state energy $E(v)$ it is sufficient to minimize $E_v[\gamma]$ over all one-particle density matrices. 
The functional $E_v[\gamma ]$ is not convex since $E_\Hxc (\rho )$ is
not convex. However, as we will prove in Appendix~\ref{theorem_one} for the exact $E_\Hxc(\rho)$ functional by relying on differentiability of $F_U(\rho)$, the following
is still true:

\begin{theorem}\label{th:global-min}
    For the functional $E_v[\gamma]$ every local minimum is a global
    minimum.
\end{theorem}

The SOEO method is a way to minimize $E_v[\gamma]$ by optimizing orbitals and occupation numbers simultaneously. Following largely the notation of Ref.~\cite{Nygaard2013}, the density matrix is parametrized as 
\begin{equation}
    \gamma (K,\theta) = C e^{-K} d (\theta) e^K C^\top = C D (K,\theta) C^\top,
\end{equation}
where we defined $D(K,\theta)=e^{-K} d (\theta) e^K$. Here, $d(\theta)$ is a diagonal matrix $d_{ij}(\theta)= 2 \delta_{ij} \cos^2 \theta_i$
in which the cosine terms ensure the occupation numbers to be between zero and two (see also \citet{DreizlerGross:book} for a similar parametrization)
and $K=-K^\top$ is a real anti-symmetric matrix that parametrizes an orthogonal rotation matrix $e^{-K}$. Finally the matrix $C$ contains the
orbitals of the current iteration step as columns in each iteration. The matrix $K$ is written as
\begin{equation}
    K = \sum_{p > q} \kappa_{pq} E_{pq}, \quad \left[ E_{pq} \right]_{ij} = \delta_{iq} \delta_{jp}- \delta_{ip} \delta_{jq}.
\end{equation}
The parameters $\theta_i, \kappa_{pq}$ are optimized every iteration. This corresponds to an adjustment of occupation numbers and 
a rotation of the orbitals. If we denote the derivative of $D(K,\theta)$ with respect to $\alpha \in \{ \theta_i, \kappa_{pq} \}$ by $D_\alpha (K,\theta)$,
we have that the energy derivative is given by
\begin{equation}
    \frac{\partial E_v}{\partial\alpha} = \tr \{ C^\top h_\s C D_\alpha \} = \tr \{ \tilde{h}_\s D_\alpha \}.
\end{equation}
Here, $\tilde{h}_\s=C^\top h_\s C$ is the one-particle KS Hamiltonian in the current orbital basis ($K=0$)
and we have
\begin{equation}
    D_{\kappa_{pq}} = [D, E_{pq}], \quad D_{\theta_p} = - 2 \sin 2\theta_p \, | p \rangle \langle p |,
\end{equation}
with $|p\rangle$ the orbitals at the current iteration step.
To conserve the particle number, a Lagrangian multiplier is used with a
Lagrangian $L=E_v[\gamma]- \lambda ( \tr (\gamma) - N)$, so that we search for a minimum on the constraint manifold of fixed particle number.
The energy gradients then have the specific forms
\begin{align}
    \frac{\partial L}{\partial \kappa_{pq}} &=  2(n_q-n_p) \tilde{h}_{\s,pq}, \\ \frac{\partial L}{\partial \theta_p} &=- 2 \sin 2 \theta_p \left( \tilde{h}_{\s,pp}-\lambda\right) ,
\end{align}
where $n_p= 2 \cos^2 \theta_p$ are the diagonal elements of $\gamma$ in the basis of the orbitals of the current iteration.
These gradients are then used in the Newton--Raphson minimization algorithm. We see that the gradient for
orbital rotations vanishes whenever $[\gamma, h_\s]=0$, so that the orbitals are common eigenvectors of
the density matrix and the KS Hamiltonian. The occupation number derivative vanishes either when $n_p \in \{0,2 \}$
or when $\tilde{h}_{\s,pp}=\lambda$ where $\lambda$ is the KS eigenvalue for a fractionally occupied state.
The algorithm converges to a ground-state density matrix when aufbau is satisfied, with possible fractional occupation
for the highest occupied levels. This can be checked by tracking the Hessian~\cite{Nygaard2013,Nygaard2013_2}, which is non-negative at convergence for aufbau states.
\begin{figure}
    \centering
    \includegraphics[width=\linewidth]{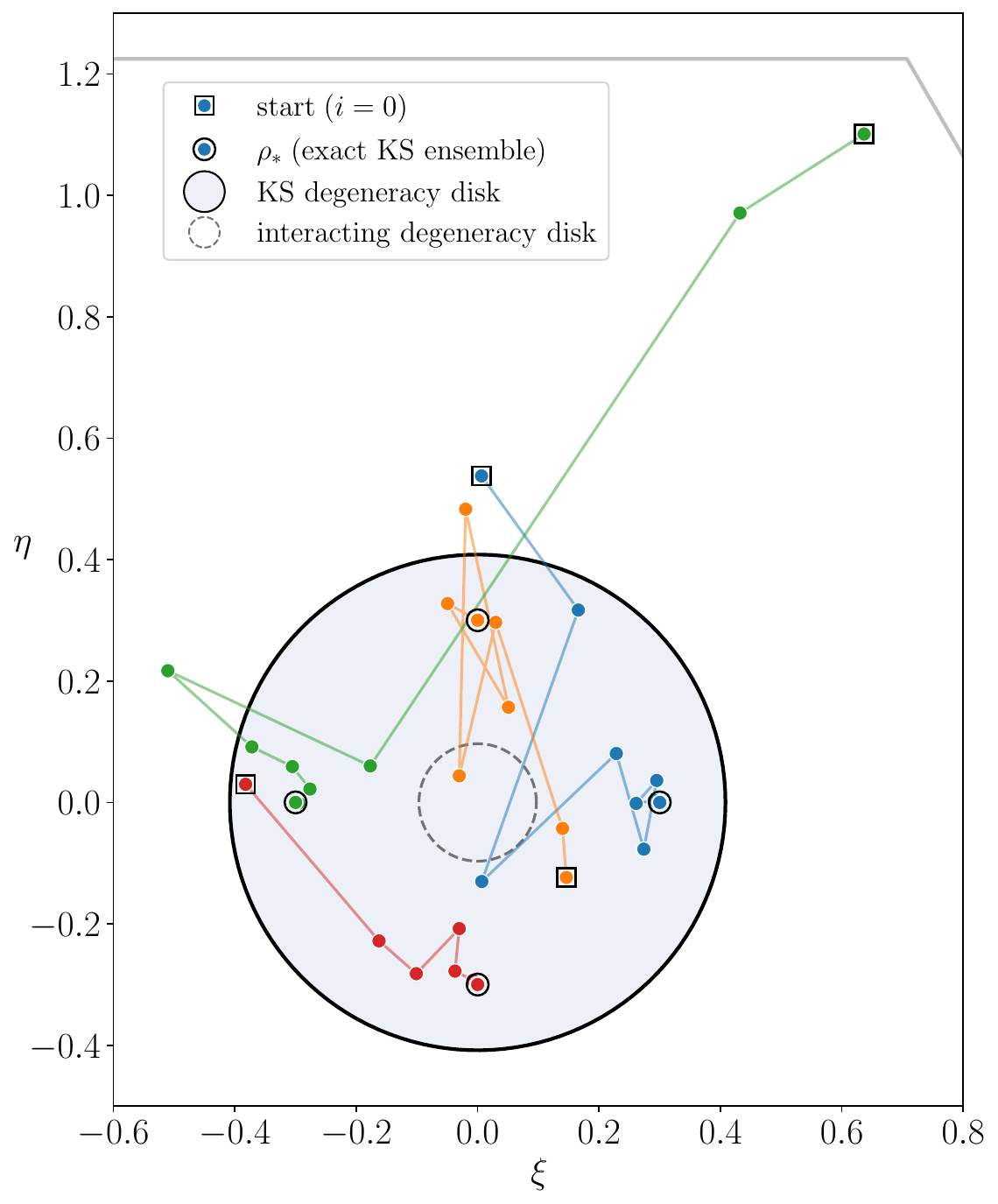}
    \includegraphics[width=\linewidth]{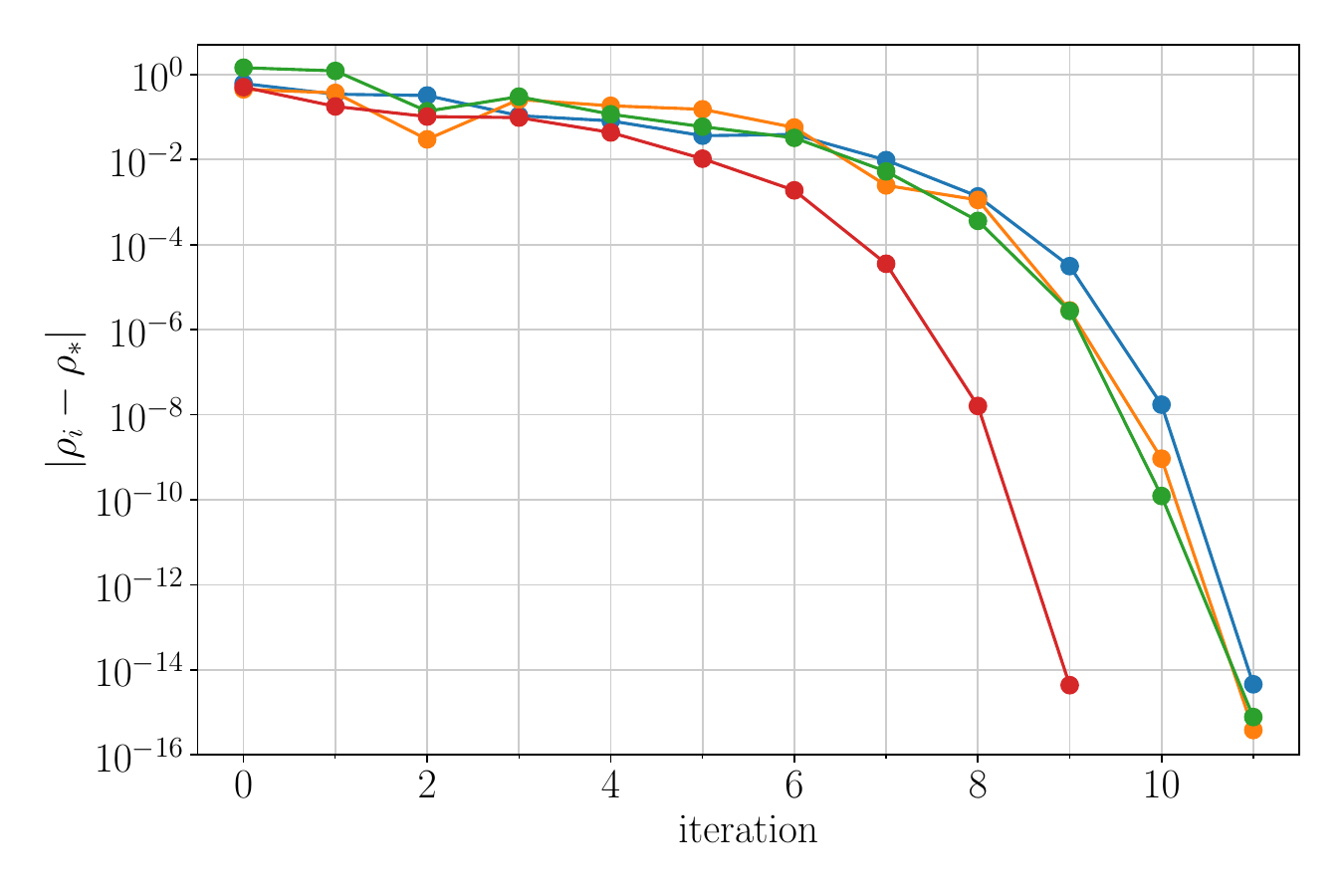}
	\caption{Upper panel: SOEO density iterates $\rho_i$ in the $(\xi, \eta)$ plane for a few representative runs. The squares denote the starting point for each run, and circles the target density $\rho_*$, which is taken to be $\rho(0.3, 0)$, $\rho(0, 0.3)$, $\rho(-0.3, 0)$, and $\rho(0, -0.3)$. The resulting runs are represented in blue, orange, green, and red respectively. The grey circle of radius $1/\sqrt{6}$ is the KS degeneracy disk, while the smaller dashed circle is the degeneracy disk of the interacting system. The grey line near the top of the diagram marks the boundary of the density domain. Lower panel: The error $|\rho_i - \rho_*|$ between the $i$-th density iterate and the target density. We see that the error decreases roughly quadratically after each iteration, and the computation typically converges to the target density in about 10 iterations.}
    \label{fig:soeo}
\end{figure}

We applied the SOEO method using the exact $E_\Hxc (\rho)$ functional to the Hubbard triangle system with $U=4$. Some typical convergence
runs are displayed in Fig.~\ref{fig:soeo}. In the figure the density is parametrized as
\begin{equation}
    \rho (\xi, \eta)= (1,1,1) + \xi \, e_\xi + \eta \,e_\eta, 
    \label{rho_uw}
\end{equation}
where
\begin{equation}
    e_\xi = \frac{1}{\sqrt{2}} (1,-1,0), \quad e_\eta = \frac{1}{\sqrt{6}}(1,1,-2).
\end{equation}
For each run we take a potential $v$ that generates a given ground-state density $\rho_*$, which lies inside the KS degeneracy disk but outside the interacting degeneracy disk. For the four example runs in Fig.~\ref{fig:soeo} the target densities are chosen to be
$\rho(\pm t, 0)$ and $\rho(0, \pm t)$ 
with $t = 0.3$.
The system typically converges in about 10 steps to a fractional state with the required target density.
The corresponding occupations can be calculated analytically,
since we know that $v_\s (\rho_*) =0$ inside the degeneracy disk. Using the orbitals $\varphi_0$, $\varphi_\theta$, and
$\varphi_{\theta+\pi/2}$ from the previous section, we can construct the
density matrix 
\begin{equation}
    \gamma = 2 |\varphi_0\rangle \langle \varphi_0 | +
    f |\varphi_\theta\rangle \langle \varphi_\theta | + (1-f)
    |\varphi_{\theta+\pi/2}\rangle \langle \varphi_{\theta+ \pi/2} |, \
\end{equation}
where $f \in [0,1]$ is a fractional occupation number. 
This yields the density $\rho_{f,\theta}$ of Eq.~\eqref{rho_f}, which can be rewritten as
\begin{align}
\rho
&=  (1,1,1) + \frac{(2 f-1)}{\sqrt{6}} ( \sin 2\theta \, e_\xi + \cos 2\theta \, e_\eta ).
\label{rho_f2}
\end{align}
From this expression we see that $f$ and $\theta$ are directly calculable from the parameters $\xi$ and $\eta$ in
Eq.~\eqref{rho_uw}. We get $f=(1+\sqrt{6} \,t)/2$ with $t=\sqrt{\xi^2+\eta^2}$ and $\theta= (\arctan (\xi/\eta))/2$, which yields $f=0.867$ for all the examples displayed in Fig.~\ref{fig:soeo}. This is exactly the occupation number given upon convergence by the SOEO algorithm. The speed of convergence is illustrated by the lower panel of Fig.~\ref{fig:soeo}, which plots the error between each density iteration and the exact ground-state density $\rho_*$. We see that the convergence is approximately quadratic, and the computation reaches the target density (to within a sufficient tolerance) usually in no more than 10--12 iterations. Since the density in Eq.~\eqref{rho_f2}
lies precisely in the interior of the degeneracy disk when $0<f<1$, we notice a direct connection between
mixed states and densities in the degeneracy region. This gives a purely geometrical view of KS convergence to mixed
states in the SOEO algorithm.

\section{Conclusions}
\label{sec:conclusions}

The aim of this work was to analyze the simplest model for which KS convergence in near-degeneracy situations can be studied, so that rigorous statements are possible using analytical
calculations rather than relying on solely numerical evidence. 
To this aim we solved the interacting Hubbard triangle for which
the degeneracy regions in density space can be calculated analytically for any two-body interaction strength $U$
and which can be analyzed semi-analytically in the case of a single on-site perturbation.
This furnished an important geometrical viewpoint in which,
by adjusting an external potential at a single site, we could find a range of potentials for which the interacting system is non-degenerate
but the ground-state densities are located in the KS degeneracy region. When insisting on real orbitals with fixed occupation in such a situation, the KS equations either do not converge or one must resort to non-aufbau states.
A practical way to achieve convergence differently is by a direct combined optimization of orbitals \emph{and occupations}
as in the SOEO approach of Nygaard and Olsen~\cite{Nygaard2013,Nygaard2013_2}.

The main result of our work consists of a fully geometrical understanding of the KS convergence problem in an exactly solvable situation. The general mechanism is that for a range of external potentials the ground-state density of the interacting system
can enter the KS degeneracy region, thus forcing the KS system to acquire fractional occupations if real KS orbitals are considered.

\section*{AI disclosure statement}
Generative AI tools (mostly Claude Opus 5.5) were used in the preparation of this work. The Python implementation of the
second-order ensemble optimization (SOEO) method was generated with 
AI assistance. They were further used for literature search, for generating figures, for basic language editing, and for checking individual derivations and calculations.
All AI-generated code, figures, and results were reviewed and verified by the authors; in
particular, the linear-algebra results were independently checked with Mathematica.
All content, interpretations, and conclusions are the sole responsibility of the authors.

\section*{Data availability}
The datasets for reproducing all displayed plots are available from the corresponding author upon reasonable request.

\begin{acknowledgments}

M.P.\ acknowledges financial support from the German Research Foundation (Grant SCHI 1476/1-1) and the ERC-2021-STG under grant agreement No.~101041487 REGAL. 
J.N., I.M., and R.v.L.\ acknowledge the Academy of Finland Grant under project number 356906.
\end{acknowledgments}

\appendix

\section{Proof of Lemma \ref{lem:complex-struct}}
\label{app:proof}

\begin{proof}
\ref{lem:complex-struct:item:eigenspace}
Let $v$ be an eigenvector of $H$, i.e., $H v = \lambda v$. Then since $H$ commutes with $\mathcal{J}$ we have
$H \mathcal{J} v = \mathcal{J}  H v =  \lambda \mathcal{J} v$. So, since $\mathcal{J} v \neq 0$ (as this would contradict $\mathcal{J}^2 v=-v$), the vector $\mathcal{J} v$ is also an eigenvector with the same eigenvalue
and moreover $\mathcal{J} v \perp v$, because $\langle v | \mathcal{J} v \rangle = 0$ since $\mathcal{J}$ is an anti-symmetric matrix.
If the dimension of the eigenspace is higher than two we can orthogonalize with respect to the found eigenvectors and repeat the same argument.\\
\ref{lem:complex-struct:item:Lagrangian-subspace}
In the new basis define $A_{ij} = \langle x_i | H x_j \rangle$ and $B_{ij} = \langle y_i | H x_j \rangle$. Then $A_{ij}=A_{ji}$ 
and we have
\be
\begin{split}
\langle y_i| H y_j \rangle &= \langle \mathcal{J} x_i| H \mathcal{J} x_j \rangle = \langle \mathcal{J} x_i | \mathcal{J} H x_j \rangle \\
&= \langle x_i | H x_j \rangle = A_{ij}.
\end{split}
\ee
Furthermore it holds
\be
\begin{split}
B_{ij} &=\langle y_i| H x_j \rangle = \langle \mathcal{J} x_i| H x_j \rangle = \langle \mathcal{J}^2 x_i | \mathcal{J} H x_j \rangle \\ 
&=  - \langle  x_i |  H \mathcal{J} x_j \rangle = -\langle H x_i | y_j \rangle = - B_{ji}.
\end{split}
\ee
\ref{lem:complex-struct:item:family}
The transformation $O(\theta) = e^{\mathcal{J} \theta}$ satisfies $O(\theta)^\top = (e^{\mathcal{J} \theta})^\top=e^{\mathcal{J}^\top \theta}
= e^{-\mathcal{J} \theta}=O(\theta)^{-1}$ and is therefore orthogonal. As the exponential of an anti-symmetric matrix it has determinant one and therefore corresponds to a rotation. We further have that for any basis $\{ v_j \}$ of our vector space
\be
\begin{split}
\langle e^{\mathcal{J} \theta} v_i | H e^{\mathcal{J} \theta} v_j \rangle &=
\langle e^{\mathcal{J} \theta} v_i | e^{\mathcal{J} \theta} H v_j \rangle \\&= \langle e^{-\mathcal{J} \theta} e^{\mathcal{J} \theta} v_i | H v_j \rangle
= \langle  v_i | H v_j \rangle
\end{split}
\ee
so rotations of the basis by $e^{\mathcal{J} \theta}$ leave the matrix elements invariant.
\end{proof}

\section{Construction of the basis and the exact eigenvectors}
\label{app:Heigs}

\subsection{Proof of Proposition~\ref{prop:blocks}}
\label{app:Heigs:proof}

The main structure of the Hamiltonian matrix follows from our Lemma \ref{lem:complex-struct}.
We only need to check that the off-diagonal $B$-blocks vanish. First of all, since $Ts \in \mathcal{D}'$, we have
from the definition of $d_\pm$ that
\be
\begin{split}
T s &= y_- + y_+  = \| y_- \|  \,d_- + \| y_+ \| \, d_+ \\ &= c_- d_- + c_+ d_+ .
\end{split}
\ee
Clearly it also holds
\be
c_\pm = \langle d_\pm |T s \rangle  =   \langle s |T d_\pm \rangle,
\ee
which gives the symmetric structure of $\mathcal{H}$ of Eq.~\eqref{Hmat_structure}.
For the elements of the $B$-block we have to calculate the matrix elements of $T$ 
between $\mathcal{J} s$ and $d_\pm$. These are the same as the corresponding matrix elements of $H$ since $W$ does not couple states in $\mathcal{S}$ and in $\mathcal{D}$. Using the fact that we deal with real inner products, we have
\begin{align}
\begin{split}
\langle \mathcal{J} s | T d_{\pm} \rangle &= - \langle  s| \mathcal{J} T d_{\pm} \rangle
\\ &= - \langle  s|  T \mathcal{J} d_{\pm} \rangle = - \langle  T s|  \mathcal{J} d_{\pm} \rangle  \\
&= - c_- \langle d_-|  \mathcal{J} d_{\pm} \rangle -  c_+ \langle d_+|  \mathcal{J} d_{\pm} \rangle = 0,
\end{split}
\end{align}
where we used that $ \langle d_\pm| \mathcal{J} d_\pm \rangle =0$ since $\mathcal{J}$ is anti-symmetric, 
and we further used that $\langle d_-|  \mathcal{J} d_{+} \rangle=\langle d_+|  \mathcal{J} d_{-} \rangle=0$ since $\mathcal{J} d_{\pm} \in W_\pm$
and $W_- \perp W_+$. We thus see from the equation above that
\be
\langle \mathcal{J} s| T d_{\pm} \rangle = 0 \quad \text{and} \quad \langle   \mathcal{J} d_{\pm} |  T s \rangle =0,
\ee
which implies the vanishing of all elements of the $B$-block.

Once a basis $(d_-,d_+,s, \mathcal{J} d_-,  \mathcal{J} d_+, \mathcal{J} s)$ for $V$ is found, Lemma~\ref{lem:complex-struct}\ref{lem:complex-struct:item:family}
tells us that $ e^{\mathcal{J} \theta} (d_-,d_+,s, \mathcal{J} d_-,  \mathcal{J} d_+, \mathcal{J} s)$ is another basis
that produces the same matrix $\mathcal{H}$.

\subsection{Explicit construction of the basis}
\label{app:Heigs:explicit}

We start by selecting a vector $s \perp s_0$. Since $s_0$ is given explicitly by Eq.~\eqref{eq:phi_functions} 
it is not hard to find one and we can take, as already noted in Eq.~\eqref{eq:s},
\be
s = \frac{1}{\sqrt{6}} ( 2 e_{123} + e_{132} - e_{231} ),
\ee
for which we get
\be
T s = - \frac{\sqrt{6}}{2} ( e_{121} + e_{122} + e_{133} - e_{233} ) .
\ee
Applying the projectors $P_\pm$ of Eq.~\eqref{projectors} to this vector and normalizing gives
\begin{align}
\label{eq:dm}
\begin{split}
d_- =& - \alpha (e_{121} + e_{122} ) - \frac{1}{\sqrt{6}} (e_{131} - e_{232} ) \\  & -  \beta (e_{133} - e_{233}), 
\end{split}\\
\label{eq:dp}
\begin{split}
d_+ =&   -\beta (e_{121} +  e_{122} ) + \frac{1}{\sqrt{6}} (e_{131} - e_{232} ) \\  & - \alpha ( e_{133} - e_{233}),
\end{split}
\end{align} 
where we defined
\be
\begin{split}
\alpha &= \frac{\sqrt{3}+1}{2 \sqrt{6}} \quad \text{and} \quad \beta = \frac{\sqrt{3}-1}{2 \sqrt{6}} .
\end{split}
\ee
We can check by explicit calculation that $d_\pm$ are indeed eigenvectors of $T_\mathcal{D}$
with eigenvalues $\pm \sqrt{3}$.
We further see that
\begin{align}
\sqrt{3} (d_- + d_+ )&= - \sqrt{3} (\alpha + \beta) \, (e_{121} + e_{122} + e_{133} - e_{233} ) \nonumber \\ 
&=  T s,
\end{align}
so that
\be
c_\pm = \langle d_\pm,T s \rangle = \sqrt{3} .
\ee
We thus obtain from Eq.~\eqref{Hmat_structure} that
\be
\mathcal{H} 
=
\begin{pmatrix}
U - \sqrt{3} & 0 & \sqrt{3} \\
0 & U + \sqrt{3}   & \sqrt{3} \\
 \sqrt{3} &  \sqrt{3} & 0
\end{pmatrix}.
\ee
The other basis functions are calculated explicitly by applying the $\mathcal{J}$-operator to them, and they are given by:
\begin{align}
\label{eq:Jdmin}
\begin{split}
\mathcal{J} d_- =& -\beta (e_{121} - e_{122} ) - \tfrac{1}{\sqrt{6}} (e_{131} + e_{232} ) \\  & - \alpha ( e_{133} + e_{233})  \\
\mathcal{J} d_+ =&  \alpha (e_{121} - e_{122} ) - \tfrac{1}{\sqrt{6}} (e_{131} + e_{232} ) \\  & + \beta ( e_{133} + e_{233}) \\
\mathcal{J} s  =& \tfrac{1}{\sqrt{2} } (  e_{132}  + e_{231} )
\end{split}
\end{align} 
This completes the construction of the basis.

\section{The eigenvectors of the \texorpdfstring{$3 \times 3$}{3x3} block}
\label{app:vij}

\subsection{Derivations for the eigenvector coefficients}
\label{app:vij:coeff}

Here we derive Eq.~\eqref{v2_coeffs} for the coefficients $v_{i,j}^2$ given in the main text. 
For the characteristic polynomials of Eq.~\eqref{Jacobi} we have
\be
\begin{split}
P_\mathcal{H} (\epsilon) &= \epsilon^3 - 2 \epsilon^2 U + \epsilon (U^2-9) + 6U \\ P_\mathcal{H}' (\epsilon) &= 3 \epsilon^2 - 4 \epsilon U + U^2-9 \\
P_1 (\epsilon) &= \epsilon^2 - \epsilon (U + \sqrt{3}) -3 \\
P_2 (\epsilon) &= \epsilon^2 - \epsilon (U - \sqrt{3}) -3 \\
P_3 (\epsilon) &= (\epsilon - U)^2 -3
\end{split}
\ee
We first note that if we define
the polynomial
\be
Q( \epsilon ) = \epsilon^2 - \epsilon \, U  -3.
\ee
we can write
\begin{align}
\epsilon \, P_\mathcal{H} (\epsilon)  &= Q (\epsilon )^2 - 3(\epsilon^2 +3) 
\label{eps_P_H}\\
P_\mathcal{H}' (\epsilon) &= 2 Q (\epsilon) + P_3 (\epsilon), 
\label{Pprime}\\
P_1 (\epsilon) &= Q(\epsilon) - \sqrt{3} \, \epsilon, \label{P1_eq}\\
P_2 (\epsilon) &= Q(\epsilon) + \sqrt{3} \,\epsilon , \label{P2_eq}
\end{align}
which leads to equations for the ratios $P_j (\epsilon_i)/P_\mathcal{H}' (\epsilon_i)$ solely
in terms of $Q_i=Q(\epsilon_i)$ and $\epsilon_i$ 
if we express $P_3 (\epsilon_i)$ in terms of
these variables, which can be done by writing
\be
P_3 (\epsilon_i ) = \frac{(Q_i +3)^2 - 3 \epsilon_i^2}{\epsilon_i^2}.
\ee
We further have from Eq.~\eqref{eps_P_H} that $3\epsilon_i^2 = Q_i^2 - 9$,
which inserted into the equation for $P_3 (\epsilon_i)$ gives
\be
P_3 (\epsilon_i) =  \frac{18}{Q_i-3}.
\label{P3}
\ee
It then follows from Eq.~\eqref{Pprime} that
\be
\begin{split}
P_{\mathcal{H}}' (\epsilon_i) &  = \frac{2 (Q_i^2- 3Q_i +9)}{Q_i-3}.
\end{split}
\ee
We can further simplify the numerator, by inserting $Q_i^2 = 3\epsilon_i^2 +9$ and $Q_i=\epsilon_i^2- U \epsilon_i -3$, giving
\be
P_{\mathcal{H}}' (\epsilon_i) = \frac{6 ( 9 + U \epsilon_i) }{Q_i-3}.
\ee
From this we find, using Eq.~\eqref{P3}, that
\be
v_{i,3}^2 = \frac{P_3 (\epsilon_i)}{P_{\mathcal{H}}' (\epsilon_i)} = \frac{3}{9 + U \epsilon_i},
\ee
while for $v_{i,1}^2$ and $v_{i,2}^2$ it follows from Eqs.~\eqref{P1_eq} and \eqref{P2_eq} that
\begin{align}
v_{i,1}^2 &= \frac{P_1 (\epsilon_i)}{P_{\mathcal{H}}' (\epsilon_i)} = 
 \frac{(Q_i -3)(Q_i - \sqrt{3} \,\epsilon_i)}{6 \,(9 + U \epsilon_i )}, \\
 v_{i,2}^2 &= \frac{P_2 (\epsilon_i)}{P_{\mathcal{H}}' (\epsilon_i)} = 
 \frac{(Q_i -3)(Q_i + \sqrt{3} \,\epsilon_i)}{6 \,(9 + U \epsilon_i )} .
 \end{align}
 The last simplification comes from writing
$R_i = Q_i-3$
and evaluating 
\begin{align}
\begin{split}
(R_i \pm \sqrt{3} \, \epsilon_i )^2 &= R_i^2 \pm 2 \sqrt{3} \epsilon_i R_i + 3 \epsilon_i^2 \\  & = R_i^2 \pm 2 \sqrt{3} \epsilon_i R_i +R_i (Q_i+3)  \\
&= R_i ( (Q_i -3) + (Q_i +3) \pm 2 \sqrt{3} \epsilon_i ) \\  &= 2 (Q_i-3) (Q_i \pm \sqrt{3} \epsilon_i),
\end{split}
\end{align}
where in the second step we used $3\epsilon_i^2=Q_i^2-9=R_i (Q_i+3)$. 
We thus find that
\begin{align}
v_{i,1}^2 &= 
 \frac{(\sqrt{3}\epsilon_i - R_i)^2}{12 \,(9 + U \epsilon_i )}, \\
 v_{i,2}^2 &=  
 \frac{(\sqrt{3}\epsilon_i + R_i)^2}{12 \,(9 + U \epsilon_i )} ,
\end{align}
which recovers Eq.~\eqref{v2_coeffs} in the main text.

\subsection{Verification of the eigenvector property}
\label{app:vij:verif}

We check that $(\mathcal{H} - \epsilon_i ) \bm{v}_i =0$. 
It is sufficient to check this without normalization factor; let $\mathbf{w}_i$ be the
non-normalized vector without the prefactor. Then we have
\begin{align}
& (\mathcal{H}  - \epsilon_i I ) \mathbf{w}_i = \nonumber \\
&=
(\mathcal{H}  - \epsilon_i I )
\begin{pmatrix}
( \sqrt{3} + U)\, \epsilon_i - \epsilon_i^2 + 6 \\
(  \sqrt{3} -U ) \, \epsilon_i + \epsilon_i^2  - 6  \\
6
\end{pmatrix}
\\ \nonumber &=
\begin{pmatrix}
P_{\mathcal{H}} (\epsilon_i) \\
- P_{\mathcal{H}} (\epsilon_i) \\
0
\end{pmatrix}
=
0,
\end{align}
where the characteristic polynomial vanishes exactly at the eigenvalues $\epsilon_i$,
so that these are indeed eigenvectors.
It only remains to check the normalization.
We have
\begin{align}
\begin{split}
\| \mathbf{w}_i \|^2 &= [ ( \sqrt{3} + U)\, \epsilon_i - \epsilon_i^2 + 6 ]^2 \\ & + [ (  \sqrt{3} -U ) \, \epsilon_i + \epsilon_i^2  - 6 ]^2 + 36  \\
&= 12 ( 9 + U \epsilon_i ) + 2 \epsilon_i \, P_{\mathcal{H}} (\epsilon_i) = 12 ( 9 + U \epsilon_i )
\end{split}
\end{align}
which establishes the normalization coefficient.

\section{Densities of the Hubbard triangle}
\label{app:densities}

In the main text, we solved the eigenvectors of the Hubbard triangle at half-filling. Next, we use them to calculate the corresponding densities and, more crucially, degeneracy regions in the density space. It is again useful to consider the different spin states $S_z$ beginning with $S_z=\pm3/2$. For both of these states, there is only one position basis vector, namely $e_{1\sigma}\wedge e_{2\sigma}\wedge e_{3\sigma}$ with $\sigma=\uparrow,\downarrow$, so these are clearly equidensity states with density $\rho_i=1$ on each site $i$. The spin $S_z=\pm1/2$ cases separate into six states with $U$-dependence and three equidensity states independent of $U$. The rotationally invariant eigenstates of $H$, given in Eq.~\eqref{eq:phi_functions} are always equidensity states independent of $U$, which can be checked by direct calculation. The six states in $(\ker \mathcal{J})^\perp$ have $U$-dependent densities, given by
\begin{align}
\rho(\Psi_i) &= (1,1,1)+\Delta \rho_i(1,1,-2), \\
\rho(\mathcal{J}\Psi_i) &= (1,1,1)-\Delta \rho_i(1,1,-2),
\end{align}
where we defined
\be
\Delta \rho_i = \frac{v_{i,1}^2-v_{i,2}^2}{2\sqrt{3}}.
\ee
As pointed out in a previous study~\cite{Penz2023geometryof}, we now see by direct calculation that the densities $\rho(\Psi_i)$ and $\rho(\mathcal{J}\Psi_i)$ are on the opposite sides of the circular degeneracy regions (for both the ground state and the excited state), because the eigenvectors $\Psi_i$ and $\mathcal{J}\Psi_i$ are real and orthogonal.
With these densities, we can compute the radii of the circular degeneracy regions of the Hubbard triangle using
\begin{align}
    \begin{split}
        r_i &= 
        \frac{1}{2} |\rho(\Psi_i) - \rho(\mathcal{J}\Psi_i) | =
        \sqrt{6}|\Delta \rho_i| .
    \end{split}
\end{align}
 Using characteristic polynomials given in Eqs.~\eqref{P1_eq} and \eqref{P2_eq}, the coefficients $v_{i,j}^2$ are obtained using the eigenvector-eigenvalue identity, and we find
\be
r_i = \sqrt{6}\left| \frac{\epsilon_i}{P'_\mathcal{H}(\epsilon_i)} \right|.
\ee

\begin{figure}
    \centering
    \includegraphics[width=\linewidth]{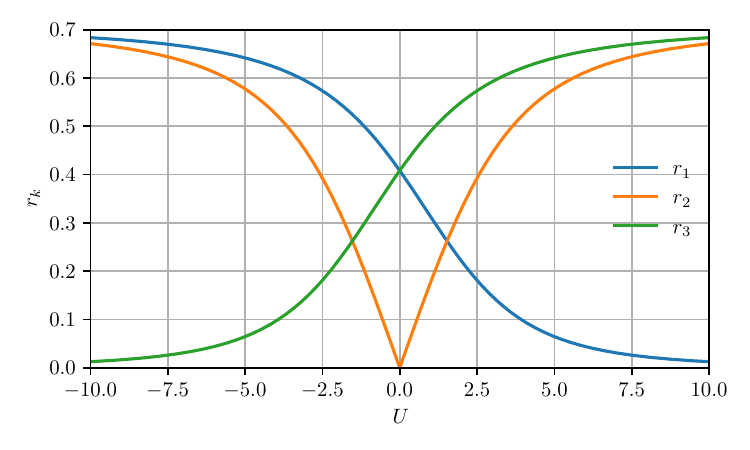}
    \caption{Radii of the degeneracy regions as a function of $U$ for the ground, first, and second excited states of Hamiltonian $\mathcal{H}$.}
    \label{fig:Deg_regs}
\end{figure}

We can simplify the derivative characteristic polynomial $P'_{\mathcal{H}}$, by writing it in terms of its roots
\be
    P_{\mathcal{H}}'(\epsilon) = 3(\epsilon-\epsilon_+)(\epsilon-\epsilon_-)
\ee
where
\be
    \epsilon_\pm = \frac{2U}{3}\pm\frac{\sqrt{27+U^2}}{3}
\ee
Using Eq.~\eqref{eq:calHepsilon}, we obtain
\be
    P_{\mathcal{H}}'(\epsilon_k) = \frac{27+U^2}{3}\left(1+2\cos\left( 2\varphi (U)+\frac{4\pi k}{3} \right) \right),
\ee
where we used the trigonometric identity $4\cos^2\varphi-1 = 1+2\cos2\varphi$. The radii of degeneracy regions are thus given by 
\be
    r_k = \left|\frac{2\sqrt{6}\left(U+\sqrt{27+U^2}\cos\left(\varphi (U)+\frac{2\pi k}{3}\right)\right)}{(27+U^2)\left(1+2\cos\left(2\varphi (U)+\frac{4\pi k}{3}\right)\right)}\right|,
\ee
where $k=1,2,3$ correspond to the eigenstates $\Psi_k$ with eigenenergies $\epsilon_k$. Table~\ref{tab:lims} gives the non-interacting and infinity limits of the radii and Fig.~\ref{fig:Deg_regs} shows the radii as a function of $U$.

\begin{table}[ht]
    \centering
    \begin{tabular}{c|c|c|c}
     & $r_1$ & $r_2$ & $r_3$ \\
     \hline
     $U\to-\infty$ & $\dfrac{1}{\sqrt{2}}$ & $\dfrac{1}{\sqrt{2}}$ & 0 \\
     $U=0$ & $\dfrac{1}{\sqrt{6}}$ & 0 & $\dfrac{1}{\sqrt{6}}$ \\
     $U\to\infty$ & 0 & $\dfrac{1}{\sqrt{2}}$ & $\dfrac{1}{\sqrt{2}}$ 
    \end{tabular}
    \caption{Infinity limits and $U=0$ values for the radii $r_k$ of the degeneracy regions corresponding to ground, first, and second excited states of Hamiltonian $\mathcal{H}$.}
    \label{tab:lims}
\end{table}

\section{Perturbed non-interacting triangle and the functional along symmetry lines}
\label{Perturbed-triangle}

Here we derive the densities of Hubbard triangle in the presence of an on-site potential
for the case $U=0$.
In that case we only need to consider a one-particle Hamiltonian given by
\be
h (w) =
\begin{pmatrix}
0 & -1 & -1 \\
-1 & 0  & -1 \\
-1  & -1 & w
\end{pmatrix},
\ee
with a perturbing potential $w$ on site $3$. 
The characteristic polynomial is given by
\be
\det (\epsilon I - h_\s ) = (\epsilon -1) ( \epsilon^2 + (1 -w ) \epsilon - (2+w) ).
\ee
The eigenvalue $\epsilon=1$ corresponds to the orbital $\phi = (1,-1,0)/\sqrt{2}$ which is anti-symmetric under the swap $\mathcal{S}_{12}$.
The remaining eigenvectors are linear combinations of the even states $e_1 = (1,1,0)/\sqrt{2}$ and $e_2=(0,0,1)$ and have 
eigenvalues
\be
\epsilon_\pm = \frac{1}{2} \left( w- 1 \pm \sqrt{(w+1)^2 +8} \right).
\ee
For $w < 0$ we have $\epsilon_- < \epsilon_+ <1$ and the ground
state Slater determinant is even under the swap $\mathcal{S}_{12}$ with energy
\begin{align}
    E_e (w)   &= 2 \epsilon_- + \epsilon_+ \nonumber \\
    &=\frac{3}{2} (w-1) - \frac{1}{2} \sqrt{(w+1)^2 +8}.
\end{align}
For $w > 0$ we have $\epsilon_- < 1 < \epsilon_+$ and so the ground state Slater determinant is odd
with corresponding ground state energy
\begin{align}
    E_o (w) = 2 \epsilon_- + 1 = w - \sqrt{(w+1)^2 +8} .
\end{align}
It thus follows from the Hellmann--Feynman theorem $\rho_{e/o,3} =\partial E_{e/o}/\partial w$ that
\begin{align}
    \rho_{e,3} &= \frac{3}{2}- \frac{1}{2} \frac{w+1}{\sqrt{(w+1)^{2}+8}}, \\
    \rho_{o,3} &= 1 - \frac{w+1}{\sqrt{(w+1)^{2}+8}},
\end{align}
and we will use this expression to express the density in terms of $w$. If we define
\be
s(w) =
\begin{cases}
 \frac{1}{2} \left(1 - \frac{w+1}{\sqrt{(w+1)^{2}+8}} \right)  & \quad w < 0 \\
- \frac{w+1}{\sqrt{(w+1)^{2}+8}} & \quad w > 0
\end{cases}
\ee
then we can write
\be
\begin{aligned}
\rho (s) &= (1,1,1) + \frac{\sqrt{6}}{2} s \, e \\
&= \left(1 - \frac{s}{2}, 1- \frac{s}{2}, 1 + s \right),
\end{aligned}
\ee
where $s \in [-1,-1/3)$ corresponds to $w>0$ (and thus to densities from odd states) and $s \in (1/3,1)$ corresponds to $w<0$ (and thus to densities from even states). 
This expression immediately yields Eqs.~\eqref{rho_e_w} and \eqref{rho_o_w} of the main text.
The case $w=0$ corresponds to all densities in the degeneracy disk and thus $s \in [-1/3,1/3]$. We can now invert the relation between $w$ and $s$ and construct the potential $w(s)$ that gives rise to ground-state density $\rho (s)$. A straightforward calculation gives
\begin{align}
w (s) = 
\begin{cases}
-1 -\frac{\sqrt{8} s}{\sqrt{1-s^2}}
& s \in (-1,-\frac{1}{3})\\
-1 -  \frac{\sqrt{2} \,(2s-1)}{\sqrt{s(1-s)}}
& s \in (\frac{1}{3},1).
\end{cases}
\end{align}
Now from the relation
\be
F_0 ( \rho (w) )  = E (w) - \rho_3 (w) w
\ee
we can calculate $F_0 (\rho (w))$ for $w>0$ and $w<0$
since both $E(w)$ and $\rho (w)$ are known analytically.
This gives
\begin{align}
    F_0(\rho (w)) =
    \begin{cases}
    -\frac{3}{2} - \frac{1}{2} \frac{w+9}{\sqrt{(w+1)^2 +8}} & w < 0 \\
     - \frac{w+9}{\sqrt{(w+1)^2 +8}} & w > 0. \\
    \end{cases}
\end{align}
Inserting the expressions for $w(s)$ then yields
\begin{align}
F_0  (\rho (s) ) =
\begin{cases}
s - \sqrt{8} \sqrt{1-s^2} &  s \in  (-1, -\frac{1}{3}) \\
-2 +s - \sqrt{8} \sqrt{s (1-s)} & s \in  (\frac{1}{3}, 1).
\end{cases}
\end{align}
If we further take into account that we have $F_0 (\rho (s)) =-3$
inside the degeneracy region (for $s \in [-1/3,1/3]$) and
can continue to the boundary of the hexagon, we obtain the expression
in the main text.

\section{Functional values on the hexagon boundaries}

\label{app:hex_boundary}

If we put an infinitely large and positive potential on site 3 the occupation on this site will be $\rho_3=0$, which implies that the wave function only contains the basis functions $e_{121}$ and $e_{122}$, so 
\begin{equation}
    \Psi = a \, e_{121} + b \, e_{122}. 
\end{equation}
Since we are outside the degeneracy region we
can choose $a,b$ to be real and choose $a \geq 0$, and since $\Psi$ is normalised $a^2+b^2=1$. Then the density is given by
\begin{equation}
    \rho
 = (2a^2+b^2, a^2+2b^2,0) = (1 +a^2,1+ b^2, 0)
\end{equation}
For the energy expectation value of $\Psi$ we have
\begin{align}
    \langle \Psi | H | \Psi \rangle &=
    2 ab \, \langle e_{121}| T  e_{122} \rangle + (a^2+b^2) U \nonumber \\
    &= U - 2 ab
\end{align}
The lowest energy is obtained when $b$ has the
same sign as $a$. Since $\rho_1 = 1 + a^2$ we
find $a=\sqrt{\rho_1-1}$  and $b=\sqrt{2-\rho_1}$
so that it follows that
\begin{equation}
  F_U (\rho) = U - 2 \sqrt{(\rho_1-1)(2-\rho_1)},
\label{FU_1}
\end{equation}
where $\rho_1 \in [1,2]$.
Similarly if we have an infinitely attractive
potential on site 3 then $\rho_3=2$ and only
wave functions with double occupations on site three contribute, i.e.,
\begin{equation}
    \Psi = a \, e_{133} + b \, e_{233},
\end{equation}
where we again can take $a,b$ real and $a \geq 0$
and $a^2+b^2=1$ and
\begin{equation}
    \rho = (a^2,b^2,2)= (a^2, 1-a^2, 2).
\end{equation}
With the same reasoning as above, we have
$a=\sqrt{\rho_1}$, $b=\sqrt{1-\rho_1}$
\be
F_U (\rho ) = U - 2 \sqrt{\rho_1 (1-\rho_1)}
\label{FU_2}
\ee 
with $\rho_1 \in [0,1]$. The equations \eqref{FU_1} and \eqref{FU_2} can be rewritten
as in Eqs.~\eqref{FU_boundary1} and \eqref{FU_boundary2} in the main text.

\section{Proof of Theorem~\ref{th:global-min}}
\label{theorem_one}

Let $\gamma_0$ be a local minimizer of $E_v [\gamma]$ with $\rho_0=\diag (\gamma_0)$ in the interior of the density domain and let $\gamma$ be any 
density matrix in the domain $\mathcal{N}$ of $E_v[\gamma]$. Since the domain $\mathcal{N}$ is convex
the density matrices $\gamma_0 + t (\gamma -\gamma_0)$ are in $\mathcal{N}$ as well for $t \in [0,1]$.
We can then consider the function
\begin{equation}
    \Phi (t) = E_v [ \gamma_0 + t (\gamma -\gamma_0) ],
\end{equation}
which is only guaranteed to be defined for $t \in [0,1]$ as $\gamma_0$ may be a boundary point of the domain $\mathcal{N}$.
Since $\gamma_0$ is a local minimizer of $E_v [\gamma]$ the function $\Phi (t)$ has a local minimum at $t=0$ and thus the right derivative of $\Phi (t)$ is non-negative at $t=0$ and we have
\begin{equation}
    \lim_{t \rightarrow 0^+} \frac{\Phi(t) - \Phi (0)}{t} = \tr \{ h_\s (\rho_0) (\gamma -\gamma_0) \} \geq 0
    \label{right_deriv}
\end{equation}
for all $\gamma \in \mathcal{N}$. The equation above says that $\tr (h_\s \gamma) \geq \tr (h_\s \gamma_0)$ which for all $\gamma \in \mathcal{N}_{\rho_0}$ is equivalent to $\tr (h \gamma) \geq \tr (h \gamma_0)$. This implies that $\tr (h \gamma_0) = F_0 (\rho_0)$ since we have found the minimum in Eq.~\eqref{eq:F0-from-constraint-set}. Writing $v_\s (\rho_0)=v + v_\Hxc (\rho_0)$, we see from Eq.~\eqref{right_deriv} that for general $\gamma \in \mathcal{N}_\rho$
\begin{equation}
    \tr (h \gamma) \geq F_0 (\rho_0) - v_\s (\rho_0) \cdot (\rho-\rho_0).
\end{equation}
Minimizing the left hand side over all $\gamma\in\mathcal{N}_\rho$ then gives
\begin{equation}
    F_0 (\rho) \geq F_0 (\rho_0) - v_\s (\rho_0) \cdot (\rho-\rho_0).
\end{equation}
Adding $E_\Hxc (\rho) + v \cdot \rho$ on both sides yields
\begin{align}
&F_U (\rho) + v \cdot \rho \nonumber \\
&\geq F_0 (\rho_0) +  v \cdot \rho  + E_\Hxc (\rho) - v_\s (\rho_0) \cdot (\rho-\rho_0) \nonumber \\
&= F_U (\rho_0) + v \cdot \rho_0 + o(|\rho-\rho_0|).
\end{align}
Here, we used differentiability of $E_\Hxc (\rho) = F_U (\rho) - F_0 (\rho)$ in order to expand $E_\Hxc (\rho) = E_\Hxc (\rho_0) + v_\Hxc (\rho_0) \cdot (\rho-\rho_0) + o(|\rho-\rho_0|)$.
Now $F_U (\rho) + v \cdot \rho$ is convex, and it is a fact that when
for a convex function $f(x)$ on a convex set it holds that $f(x) \geq f(x_0) + o (|x-x_0|)$ then
$x_0$ is a global minimizer of $f$. Hence $\rho_0$ is a global minimizer of $F_U (\rho) + v \cdot \rho$ and
\begin{equation}
    E_v [\gamma_0] = F_U (\rho_0) + v \cdot \rho_0 = E (v)
\end{equation}
such that $\gamma_0$ is a global minimizer of $E_v [\gamma]$.

\bibliography{refs}

\end{document}